\documentclass{jpc}%


\PassOptionsToPackage{hyphens}{url}\usepackage{hyperref}
\hypersetup{
colorlinks=true,
linkcolor=blue,
citecolor=blue,
urlcolor=blue,}

\usepackage{amsmath}

\usepackage{float}
\usepackage{tabularx}
\usepackage{booktabs}
\usepackage{multirow}
\usepackage{pgfplotstable} 
\pgfplotstableread[col sep=comma]{data/evaluation.csv}\edata
\pgfplotstableread[col sep=comma]{data/id.csv}\idata
\pgfplotstableread[col sep=comma]{data/disrupt.csv}\ddata
\definecolor{color1}{HTML}{7A52A6}
\definecolor{color2}{HTML}{C1A9D2}
\definecolor{color3}{HTML}{96D274}
\definecolor{color4}{HTML}{39A432}
\definecolor{color5}{HTML}{333333}

\AtBeginDocument{%
  }
\usepackage{subcaption}
\usepackage{threeparttable}

\usepackage{array}

\usepackage{url}
\pgfplotsset{compat=1.18}

\usepackage{natbib} 
\usepackage[ruled]{algorithm2e}
\theoremstyle{plain}%

\begin{document}

\title[When Privacy Notices Matter]{When Privacy Notices Matter: Investigating the Impact of Timing and Frequency on the Salience of iOS App Privacy Notices}

\author[J.~Yan]{Jialiang Yan}
\address{University of Alberta}
\email{jy843@gwmail.gwu.edu}

\author[G.~Gorgun]{Guher Gorgun}
\address{University of Georgia}
\email{gorgun@uga.edu}

\author[K.~Tilbury]{Kyle Tilbury}
\address{University of Waterloo}
\email{ktilbury@uwaterloo.ca}

\author[B.~Kacsmar]{Bailey Kacsmar}
\address{University of Alberta}
\email{kacsmar@ualberta.ca}

\begin{abstract}
  \noindent In recent years, the mobile app privacy landscape has evolved, with companies, specifically Apple and Google, including privacy nutrition labels in their app stores. However, one critical factor that influences the efficacy of privacy notices, the timing of their display, remains underexplored in this new context. 
  Because privacy labels are now always shown in the app store, any additional notice also increases how often users see it.
  Timing can therefore no longer be studied separately from frequency.
  Hence, we advance the understanding of timing and frequency in regards to privacy labels by conducting a between-subjects online simulation study ($N = 283$) with iPhone users in the United States. We used a high-fidelity animated and interactive web app that renders the full iOS app installation–to–usage journey. Participants first experienced one of nine timing conditions in our web app and then were asked to recall the information provided in the privacy notices they were shown. Based on our results, app stores and developers should provide privacy nutrition labels in the app before users engage with the app’s primary functionality, as this timing was the most promising among the timings we tested. Further, our qualitative analysis indicates that privacy notices should be shown more than once but no more than twice, since a single display instance is easily missed or ignored, while more than two instances can annoy and frustrate users. By contributing to the current body of work on improving privacy nutrition labels, our findings help app stores and developers design more salient privacy notices.
\end{abstract}

\maketitle

\section{Introduction}

\begin{figure*}[t]
  \centering
  \begin{subfigure}[t]{0.3\linewidth}
    \centering
    \includegraphics[width=0.6\linewidth]{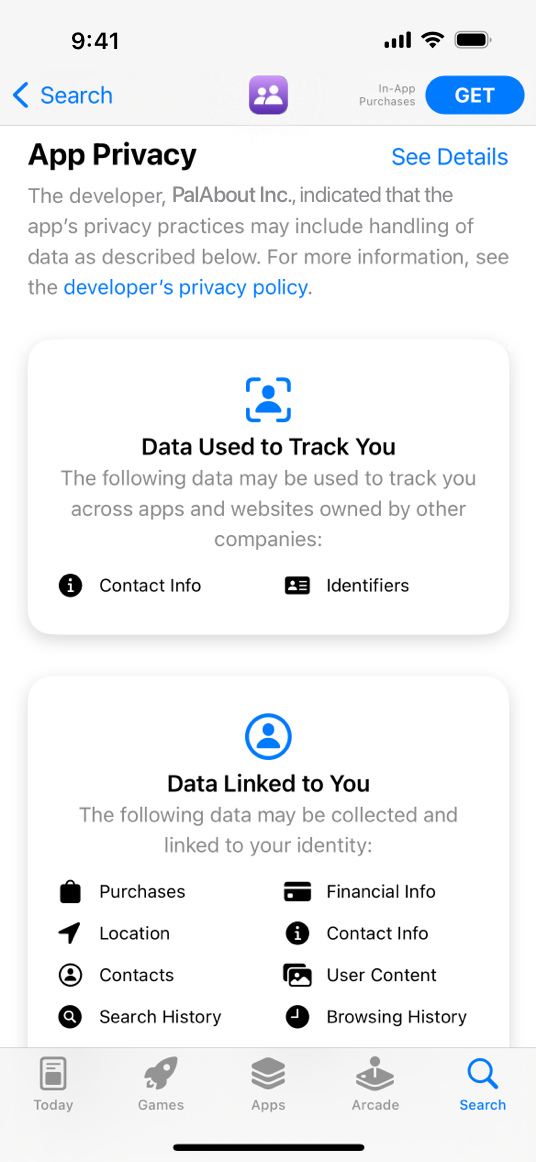}
    \caption{Apple Privacy Labels (APL).}
    \label{fig:appleprivacylabel}
  \end{subfigure}
  \hfill
  \begin{subfigure}[t]{0.3\linewidth}
    \centering
    \includegraphics[width=0.6\linewidth]{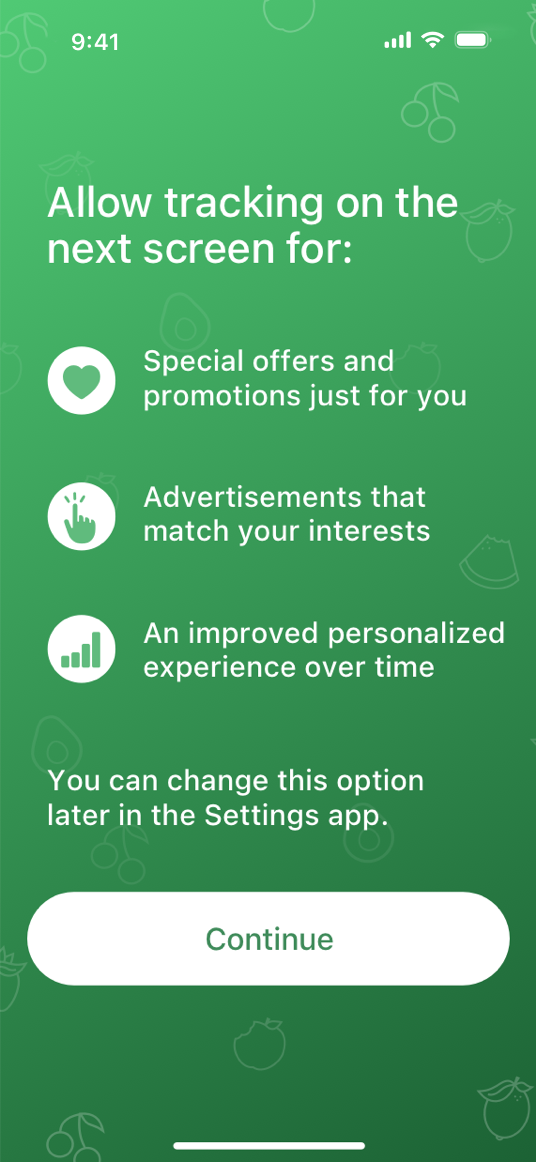}
    \caption{First-Use Privacy Notices.}
    \label{fig:firstyseprivacynotices}
  \end{subfigure}
  \hfill
  \begin{subfigure}[t]{0.3\linewidth}
    \centering
    \includegraphics[width=0.6\linewidth]{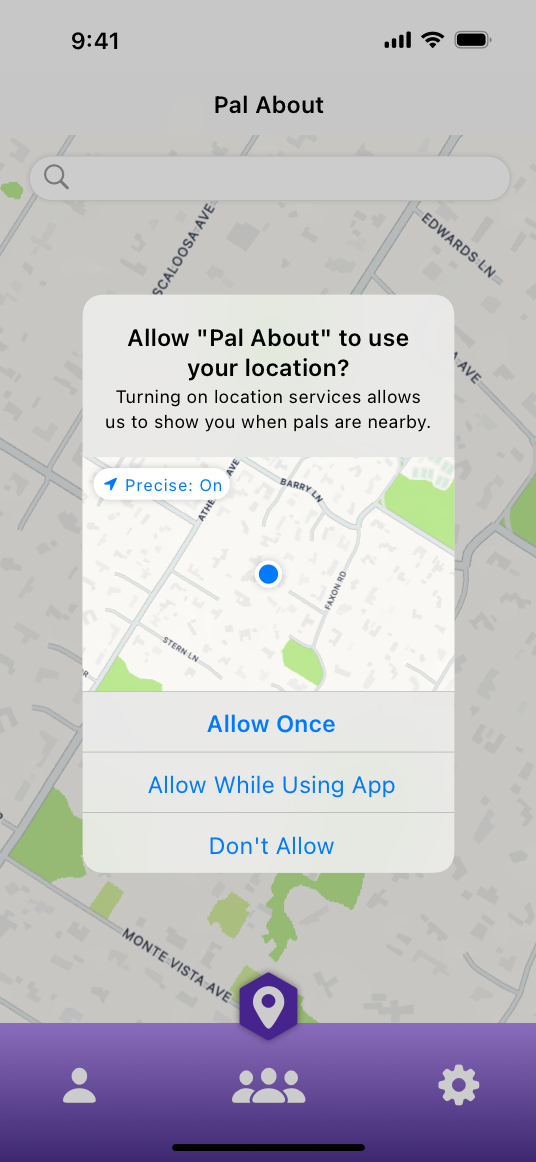}
    \caption{Runtime Permission Requests.}
    \label{fig:runtimepermissinrequests}
  \end{subfigure}
  \caption{There are three main types of privacy notices of relevance to our work, which each occur at three different times in the app acquisition and use process. These images are sourced from Apple's documentation~\cite{ApplePrivacyDesign}.}
  \label{fig:privacynoticeoverviewliterature}
\end{figure*}

Privacy notices are communications used to inform data subjects about data use practices.
Privacy policies are the most prevalent form of them, but are limited in readability. 
Since this limitation hinders the positive impact of requiring organizations to be compliant with relevant laws and policies, alternative privacy notices have been proposed over time~\cite{jensen2004privacy, mcdonald2008cost, cranor2012necessary,7958626}. 
One such proposal, privacy nutrition labels, has been demonstrated to have significant positive effects on accuracy, reading speed, and users' satisfaction~\cite{kelley2009nutrition, kelley2010standardizing, Apple2020PrivacyLabels, Google2022DataSafety}. 
Ten years later, Apple and Google introduced their mandatory smartphone privacy nutrition labels: Apple Privacy Labels (APL) in December 2020 and Data Safety Section (DSS) in July 2022, marking the first large-scale implementation of the ``privacy nutrition label'' in industry~\cite{Apple2020PrivacyLabels, Google2022DataSafety}. 
 
However, APL and DSS still suffer from inaccuracies and poor usability~\cite{koch2022keeping, lin2023data, zhang2022usable, keswani2025user}. 
For instance, users report issues with the salience of the notices; with their experiences being that it is easy to miss critical information~\cite{lin2023data, zhang2022usable}. 
The salience of privacy notices refers to whether ``informational privacy is prominent in a person's awareness or their memory of past experience''~\cite{williams2016privacy}. Salience is essential for effective user awareness~\cite{ebert2021bolder}.

We know timing influences salience for other privacy notices that predate privacy nutrition labels~\cite{balebako2015impact, schaub2015design, schaub2017designing}.
Balebako et al. demonstrated that displaying a privacy notice in the app was the most salient of the considered conditions in 2015~\cite{balebako2015impact}. However, it only examined what are now outdated scenarios where privacy notices were one-time occurrences and without the presence of privacy nutrition labels~\cite{balebako2015impact}. 
In the past decade, the adoption of privacy nutrition labels by organizations like Apple and Google in 2020 and 2022 and the adoption of legal changes like GDPR and CCPA have fundamentally changed how and when users encounter privacy information~\cite{CCPA,european_commission_regulation_2016}. 
Because the App Store label is now mandatory, timing can no longer be studied in isolation: any additional notice adds an exposure, so changing when a notice is shown also changes how often users see it.
This leaves us with the challenge of identifying the optimal timing and frequency of privacy notices that best fit the current privacy landscape.

Prior work further found that the awareness and discoverability of APL were low, calling for more salient display of APL~\cite{zhang2022usable}.
Hence, the effects of different timings on the salience of smartphone privacy notices, particularly in the context of APL, warrants thorough empirical study.
To this end, we address the following research questions (RQs):
\begin{itemize}
  \item [] \textbf{RQ1}: What is the impact of timing and frequency on the salience of smartphone app privacy notices?
  \item[] \textbf{RQ2}: What is the impact of timing and frequency on user satisfaction with smartphone app privacy notices?
\end{itemize}

To address our research questions, we conducted a between-subjects online simulation study ($N=283$) with iPhone users in the United States. Each participant first proceeded through an animated and interactive simulation of the iOS app installation–to–usage journey for a news app. During this simulated experience, participants were randomly assigned to one of our nine conditions (independent variable), which combined the mandatory app store display with additional display points: install, first use, and during use (see Section~\ref{sect:methodology}).
After the simulation, participants were presented with a questionnaire that examines their recall and their perceptions of their experience. 
We use the correct recall of privacy information (dependent variable) as a proxy for notice salience (RQ1).
We operationalize satisfaction through three measures: perceived notice disruption, understanding of the notice, and informed decision-making (RQ2; Section~\ref{sect:dataanalysis}).
 
Our findings provide empirical evidence to encourage the deployment of first-use privacy notices and for developers to incorporate privacy label elements into these notice designs.
Providing privacy nutrition labels when users first open the app, before they begin engaging in the main functionality of the app, was the most promising timing among those we tested. 
In summary, we propose a new user-friendly practice for displaying privacy nutrition labels and their designs.

\section{Related Work}
\label{sec:related}
We have organized the related work into an overview of iOS privacy notices in the literature, challenges in privacy decision making, and research on design variants of privacy notices. 

\subsection{Privacy Notices}
Privacy notices are methods by which information is conveyed to smartphone users who make numerous privacy decisions during the installation and use of an app~\cite{bonne2017exploring, choi2018role}.
According to Apple developer documentation, there are three types of privacy notices in iOS: Privacy Nutrition Labels (also referred to as ``Apple Privacy Labels'' or ``APL''), First-Use Privacy Notices, and Runtime Permission Requests~\cite{ApplePrivacyDesign}, each illustrated in Figure~\ref{fig:privacynoticeoverviewliterature}.

\subsubsection*{Privacy Nutrition Labels}
Privacy nutrition labels are as a standardized format to facilitate more effective communication of privacy policies~\cite{kelley2009nutrition, kelley2010standardizing}. 
Real-world implementations of privacy nutrition labels, APL and DSS, have been evaluated in terms of their potential for inconsistencies, inaccuracies, and poor usability~\cite{balash2024would, lin2023data, scoccia2022empirical, koch2022keeping, kollnig2022goodbye, zhang2023privacy, zhang2022usable, balash2023poster, khandelwal2023comparing, 280290, li2022understanding, keswani2025user, yan2025understanding}. 
Dynamic and static measurement research indicates that the privacy information in APL and DSS may be neither accurate nor consistent~\cite{scoccia2022empirical, koch2022keeping, zhang2023privacy, balash2023poster, khandelwal2023comparing}. 
Developers also face many challenges, including difficulty in understanding expressions in Apple's documentation, that hinder their ability to create accurate and consistent privacy nutrition labels~\cite{280290, li2022understanding}. 
Furthermore, technical terms in APL such as ``track'' are difficult for users to understand~\cite{lin2023data, balash2024would, keswani2025user, yan2025understanding}.
While the literature on privacy nutrition labels shows many issues to overcome, Cranor proposed two suggestions as potential mitigators in a viewpoint article~\cite{cranor2022mobile}. 
First, it is suggested that privacy labels should be placed prominently in app stores where they are visible without scrolling. 
Second, privacy label elements should be integrated within the app~\cite{cranor2022mobile}. 
Our research provides empirical evidence to support both of these suggestions as impactful strategies to be adopted within mobile app stores and apps.

\subsubsection*{First-Use Privacy Notices}
When first opening an app, privacy information can be displayed to users through \textit{First-Use Privacy Notices}, usually accompanied by the app functionality introduction (shown in Figure~\ref{fig:firstyseprivacynotices}).
While few studies have explored first-use privacy notices, Ebert et al. suggest that displaying privacy notices noticeably in a dedicated page of the app could improve the notice's salience~\cite{ebert2021bolder}. Informed by their suggestion, we include such a display as a case within our simulation to investigate the effectiveness of noticeable first-use privacy notices at different timing conditions.

\subsubsection*{Runtime Permission Requests}
Notices displayed to users in real-time during app use, asking them to grant specific permissions for accessing personal data (i.e., location, contacts) are \textit{Runtime Permission Requests} (shown in Figure~\ref{fig:runtimepermissinrequests}).
Since users can permit or deny a privacy permission request based on the context, runtime permission requests support users in making informed decisions~\cite{bonne2017exploring}.
Although some runtime permission requests are self-explanatory, for cases where the purpose of a permission request is not straightforward, the context itself may be insufficient to explain the purpose, regulating privacy notices with detailed rationales as supplements to these requests~\cite{liu2018large}. 
Furthermore, Elbitar et al. found that despite the timing of runtime permission requests, whether first use or during use, the ``permission decisions mainly depend on the individuality of users''~\cite{elbitar2021explanation}.
While it is informative to the community to understand whether and how participants proceed with their decision-making, as in these past works, our study focuses on participants' retention of privacy information from these notices.

\subsection{Privacy Decision Making}
During the installation and use of an app, smartphone users face numerous privacy decisions~\cite{bonne2017exploring, choi2018role}.
These decisions can be heavily influenced by both empirical biases and heuristics~\cite{acquisti2017nudges}. The information asymmetries between service providers and users can hinder informed decision-making~\cite{acquisti2005privacy} and people may do a quick cost-benefit analysis when they make privacy decisions~\cite{PrivacyInContext, acquisti2017nudges}.
For example, during use, the decision-making about whether to delete the app is on-going because users may download many apps, try them out, and determine which one suits them best~\cite{kelley2013privacy}.
Users may also prioritize immediate gratification over potential risks, making trade-offs that could harm their future utility~\cite{acquisti2005privacy}. Therefore, the timing of privacy notices is important to provide users with both the necessary context and sufficient time to evaluate the corresponding risks and benefits~\cite{egelman2009timing, adjerid2013sleights, balebako2015impact}.

\subsection{Salience and Variants}
Privacy notice variations in the literature that attempt to improve salience employ strategies such as changing appearance~\cite{ebert2021bolder, stover2021investigating, choe2013nudging}, changing placement of the notices~\cite{steinfeld2016agree, 298912}, changing the timing~\cite{balebako2015impact}, and repeating them~\cite{anderson2015polymorphic}.
In terms of visual impact, Ebert et al. found that presenting privacy notices exclusively and prominently on a whole screen had a significant and positive effect on raising users' awareness~\cite{ebert2021bolder}. 
Similarly, participants were more likely to read and understand privacy policy information when it was displayed by default rather than accessible only by following a link~\cite{steinfeld2016agree}. 
Further, notices benefited from not requiring prior knowledge to comprehend them~\cite{stover2021investigating}.
In short, salient placement of concise and intuitive notices could improve their usability.
 
In terms of temporal impact, Balebako et al. conducted both an online experiment and a field study in 2015 to examine how the timing of privacy notices affected their salience on Android. They found that notices within the app were the most salient to users~\cite{balebako2015impact}. Despite this previous result, both Android and iOS still leave it up to the app developer to decide whether to provide and when to provide privacy notices~\cite{ApplePrivacyDesign, GooglePermission}. 
This may be attributable to the scarcity of literature on when to present privacy notices to render them more salient for the user. 
Thus, the situation calls for research on when to present privacy notices to best help users make informed decisions, which is the focus of our work.

\section{Methodology}
\label{sect:methodology}
The following details our study procedure, study apparatus, timing conditions, participant recruitment, participant demographics, and ethical considerations. 
The code for our web app, the script for our statistical analysis, and the aggregated data behind our tables and figures are available in the supplemental materials in~\citet{yan2026supp}.

\subsection{Study Procedure}
Our online experiment consisted of a main study hosted in our simulation web app (details in Section~\ref{sect:studyapparatus}) and a post-study survey hosted on Qualtrics~\cite{qualtrics}, a widely used survey platform. The whole experiment followed five sequential steps:
\begin{description}
   \item[Main Study] (1) obtained consent and provided study instructions, (2) app installation process via our simulator interface, (3) participants completed a distractor task to simulate real-world app use,
   \item[Post-study Survey] (4) participants responded to our recall questions to assess the salience of the notices, and (5) participants responded to prompts about their privacy behaviours, their perspective on the notice's effectiveness, and their demographic data.
\end{description} 

\begin{figure*}[ht]
  \centering
  \begin{subfigure}[b]{0.3\linewidth}
    \centering
    \includegraphics[width=0.6\linewidth]{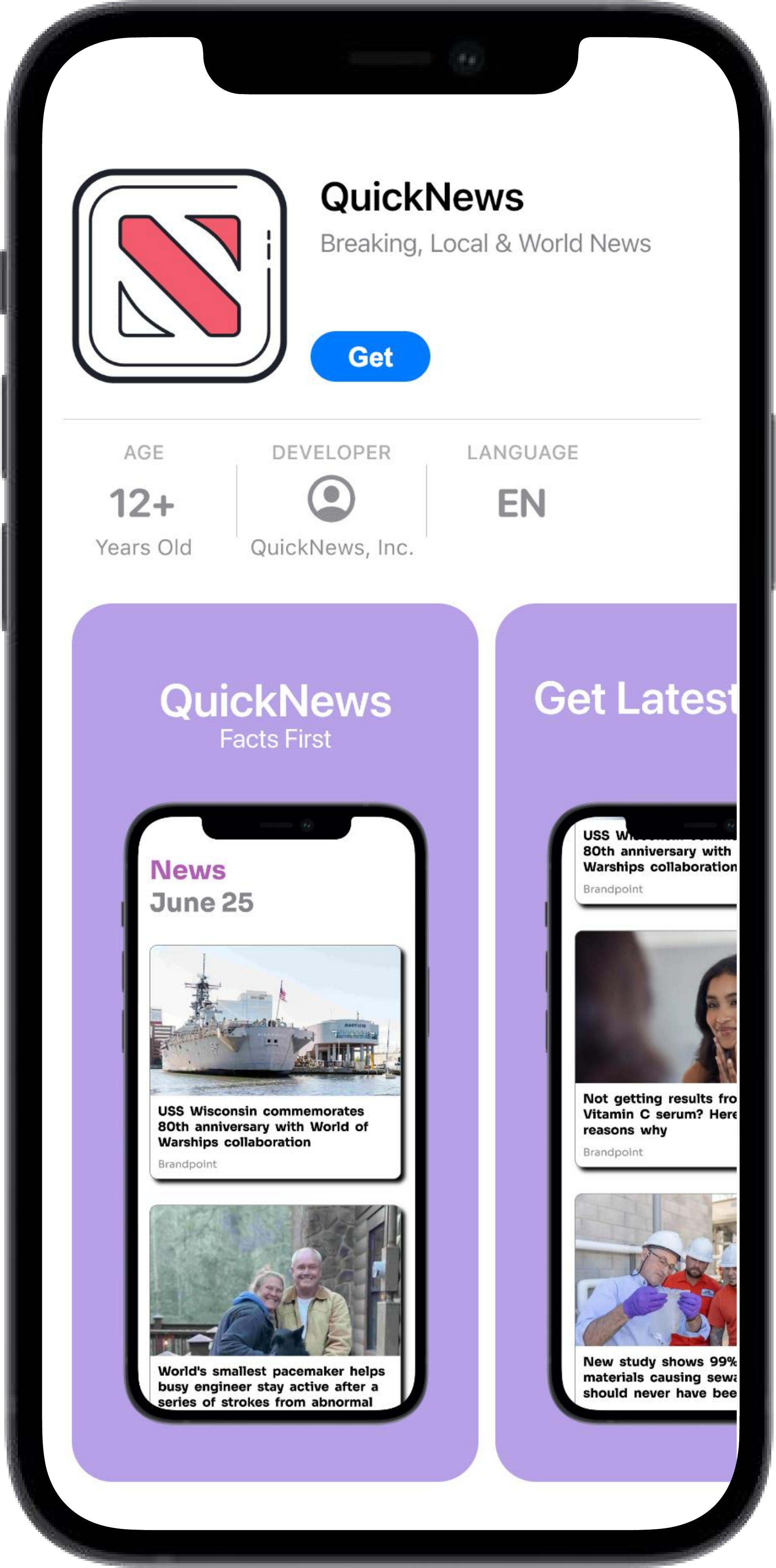}
    \caption{Our Simulated App Store.}
    \label{fig:figureappstore}
  \end{subfigure}
   \hfill
  \begin{subfigure}[b]{0.3\linewidth}
    \centering
    \includegraphics[width=0.6\linewidth]{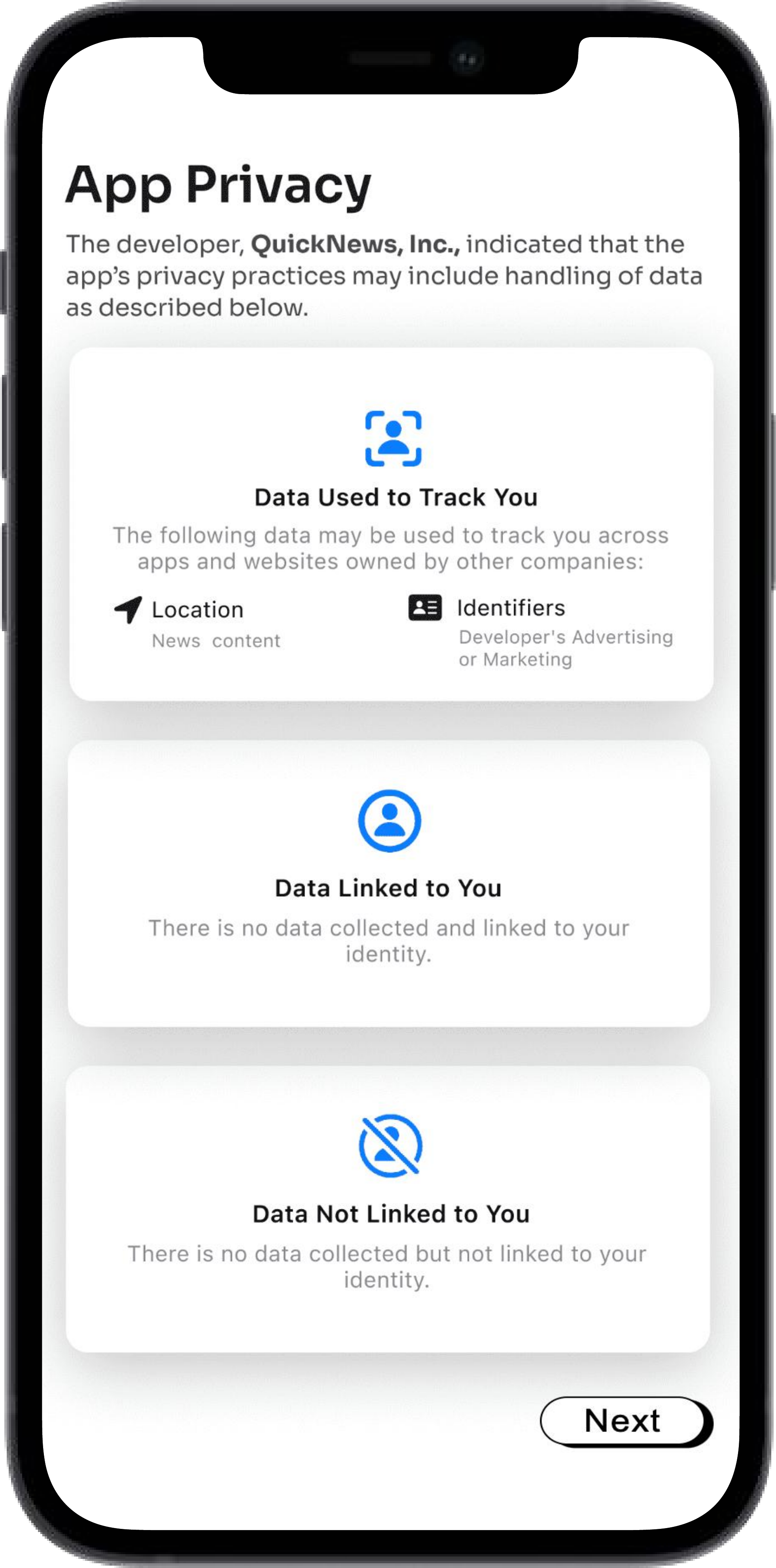}
    \caption{Our Privacy Notice.}
    \label{fig:figureprivacynotice}
  \end{subfigure}
  \hfill
    \begin{subfigure}[b]{0.3\linewidth}
    \centering
    \includegraphics[width=0.6\linewidth]{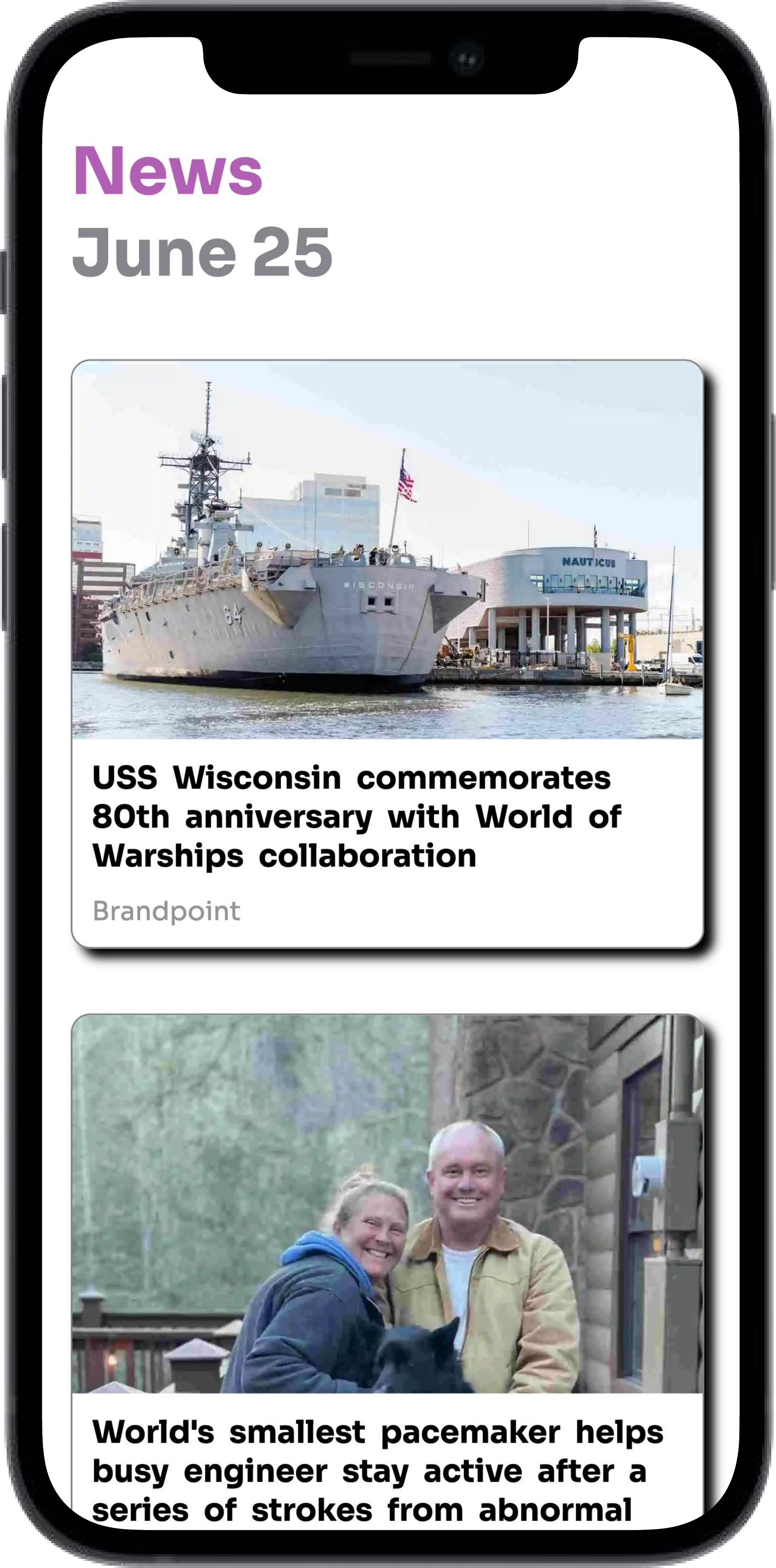}
    \caption{Our Fictional News App.}
    \label{fig:figurenewsapp}
  \end{subfigure}
  \caption{Screen captures from our interface shown as they would appear on a participant's device. These screens illustrate the three main interfaces that simulate the app installation process from installation via app store to app use. }
  \label{fig:simulationwebapp}
\end{figure*}

\subsubsection*{Main Study Procedure}
Participants recruited from Prolific were directed to our web app, which displayed the consent form~\cite{prolific}. After providing consent, they received study instructions. To counteract the increased attention participants would pay if they were told our study was about privacy notices, we created a cover story in the study instructions ~\cite{mitchell1988research}. We informed participants that we aimed to investigate and improve the user experience from iOS app installation to use and that they would experience this process.  

They were then directed to our simulated iOS app store. 
We provide samples of our interface and details of our simulator in Section~\ref{sect:studyapparatus}.
Our participants directly entered the app product page for our fictional app, rather than going to a fictional store search page, which made the process clear and concise, avoiding unnecessary extra steps. 
When the participant clicked the ``Get'' button, we replaced the button with a loading animation to simulate the downloading process as it would occur in the actual app store. After the fictional installation was completed, the button changed to ``Open''. 
Participants then clicked the open button to jump to our fictional news app. The process also included the app switch animation on iOS. After entering the news app, participants completed the distractor task by choosing and reading news articles they were interested in for two minutes. Participants saw privacy notices according to whichever of the nine timing conditions (further details in Section~\ref{sect:timingconditions}) they were randomly assigned to.  

We elected to employ an online simulation rather than have participants download actual software. Prior research showed that online experiments and field experiments of the same interface design produced similar results~\cite{balebako2015impact}. Additionally, simulation is safer than conducting such experiments on real apps, which would have required participants to use non-app-store sources.

\subsubsection*{Post-study Survey Procedure}
After completing the distractor task, participants were automatically directed to an exit survey hosted on Qualtrics, which received their Prolific IDs from our web app.
The survey questions proceeded through recall-based questions about the app and the notices, general privacy notice evaluation questions, privacy behaviour questions, and demographic questions. 
For each of the questions, the order of the available answer options was randomized, with the exception of ``Others'' and ``I don't remember'', which were both fixed as the last two responses.
We collected participants' self-reported privacy behaviours to gain insight into their prior experience with privacy notices. 
Altogether, the exit survey allowed us to evaluate participants' recall of the notice and app, and their satisfaction with the privacy notice. 
After they completed the recall questions, we informed them about the real purpose of our study and provided them with the opportunity to withdraw their responses (see Section~\ref{sect:ethics}).
Our full survey is included as Appendix~\ref{app:surveyquestions}.   

\subsection{Simulation Web App}\label{sect:studyapparatus}
Mobile app installation is typically facilitated through the devices' app store for both the iOS and Android ecosystems. As modifying the official App Store is unrealistic, we developed a simulation of the installation and use of a smartphone news app to serve as the main study apparatus. We provide samples of our simulation app interface in Figure~\ref{fig:simulationwebapp}. 
Our simulation consisted of an interface simulating the App Store product page (shown in Figure~\ref{fig:figureappstore}) and an interface simulating the fictional news app we created called ``QuickNews'' (shown in Figure~\ref{fig:figurenewsapp}). 
Our simulation platform was a web app with the back-end implemented in Express and MongoDB and the front-end implemented in React.

\subsubsection*{Screening to Facilitate Simulator Immersion} We required our participants to only use a device in iOS, since that was what we simulated. 
Consequently, we restricted participants in our experiment to participate only via iPhone. 
Our restriction was also to counteract confounding influences from participants using computers as past findings suggested users are more concerned with privacy on their phones than on their laptops~\cite{10.1145/2335356.2335358, barth2017privacy}. 
Overall, requiring our participants to use an iPhone increased the immersion of our simulation as it was displayed on the device that our interface emulated.

\subsubsection*{App Store Interface} 
For our study, we simulated the App Store interface as shown in Figure~\ref{fig:figureappstore}. 
Since our app was fictional, we also took steps to counteract the influence of extraneous information that could impact participant behavior, while fitting within our cover story of a \textit{new app experience study}. 
Specifically, for our app, the ``Ratings \& Reviews'' section of our product page only displayed the message ``This app hasn't received enough ratings or reviews to display a summary''. 

\subsubsection*{Fictional News App ``QuickNews''} 
Once a participant arrived at our news app interface, our ``QuickNews'' app displayed six news articles available for the participants to choose to read (articles were taken from a website offering free news content\footnote{www.brandpointcontent.com, last accessed Nov 24, 2025}).
In order to prevent unpredictable influences of news content on participants, we excluded articles about politics or other sensitive topics.
We chose to develop a fictional news app as it was simple and easy for the participants to use.
Compared with privacy-sensitive apps such as apps in health or finance, it avoided strong prior expectations in a specific domain and provided a neutral baseline. Additionally, our ``QuickNews'' app intrinsically provided an effective distractor task. We tested participants' recall of the fictional news articles, which effectively captured the participants' attention for a period of time.
We recorded the time participants spent on every page, and we recorded the time spent on every privacy notice for our analysis.

\subsubsection*{Privacy Notice Design}
The final component of our interface was the ``App Privacy'' section (Figure~\ref{fig:figureprivacynotice}).
The notices in our study were based on APL, which has two forms: the compact label shown on the app product page and the expanded label accessible through a ``See Details'' link in the top right of the compact label.

Data collection practices in APL are categorized into three groups. ``Data Used to Track You'' refers to data used by the app or third-party advertisers to track users' activity across different apps and websites over time. ``Data linked to you'' includes any information tied to the user's identity and explicitly includes any personal information as defined under relevant privacy laws. 
``Data not linked to you'' includes data collected but not linked to a user's identity~\cite{lin2023data}. Data collection practices are displayed as blocks containing specific types of collected data in the compact label. Users can access the use of each specific data type in the expanded label. 
All our privacy notices were presented in the form of adjusted iOS App Privacy Labels which only displayed the compact label.
Specifically, in our interface, data category boxes (i.e., ``Data Used to Track You'', ``Data Linked to You'', and ``Data Not Linked to You'') were always displayed. 
In the real environment, the Apple App Store omits the box when no data is collected (i.e., ``Data Linked to You'' and ``Data Not Linked to You''). 
We included them despite the current iOS default, as users are prone to misunderstand the exclusion. In the case of a box being excluded, users often believe that the data is being collected but not disclosed~\cite{lin2023data, zhang2022usable}. 

In selecting what information our fictional app should collect, we chose to focus on information people are expected to care about~\cite{balebako2015impact}. The top five most concerning issues about data privacy for smartphone users, according to a survey in 2019, were ``Identity theft and fraud'', ``Stolen passwords'', ``Not knowing what personal information is being used for'', ``Information being sold for profit'', and ``Location tracking''~\cite{Statista2019}. Among those, we selected the concerns most appropriate for our news app, which did not require participants to make their own user accounts in our system. As a result, we selected ``Location'' and ``Identifiers'' as the data collection categories and included these categories in our privacy notice to align with one of the suggestions we empirically tested, specifically the recommendation for their inclusion by Lin et al.~\cite{lin2023data}. 

\begin{table}[ht]
\caption{An overview of our nine timing conditions. Each timing condition shows a privacy notice between one and four times, with the specific timings corresponding to some subset of the following five basic parameters: App Store Standard (A1), App Store
Prominent (A2), Installation Confirmation (B), First Use (C), and
During Use (D). Timing conditions that occur in reality are marked with an asterisk (*)}
\centering
\begin{tabular}{ccccc}
\toprule
\textbf{Cond.} & \textbf{App Store} & \textbf{Install} & \textbf{First Use} & \textbf{During Use} \\ \midrule
1* & A1 & - & - & - \\
2 & A2 & - & - & - \\
3 & A1 & B & - & - \\
4* & A1 & - & C & - \\
5 & A1 & - & - & D \\
6 & A1 & B & C & - \\
7 & A1 & - & C & D \\
8 & A1 & B & - & D \\
9 & A1 & B & C & D \\ \bottomrule
\end{tabular}
\label{tab:timingconditionsoverview}
\end{table}

\subsection{Timing Conditions} \label{sect:timingconditions}
We designed nine timing conditions as our independent variable.
To do this, we first defined five basic timing parameters. 
We then constructed our final nine timing conditions as combinations of our basic timing parameters and provided an overview of these conditions in Table~\ref{tab:timingconditionsoverview}.
When developing our parameters and conditions, we first analyzed the typical journey of an iOS user installing and using an app. This process identified four key stages, which we call basic timing parameters, where privacy notices could be displayed: app-store display, install display, first-use display, and during-use display.
Besides the basic timing parameters, we also designed two placement parameters for privacy notices in the App Store: one matching the actual App Store and another where we placed the notice more prominently. Our placement parameters allowed us to make an additional comparison as to the potential influence of the nutrition label placement as a confounding factor. 
Our nine timing conditions were constructed from the following five basic timing parameters. For convenience, we used letters to represent them and included samples of screens displaying the notices in the appendix as Figures~\ref{fig:appstoreplacement}, \ref{fig:BandC}, and \ref{fig:D1andD2}.
\begin{description}
   \item[A1] The privacy notice was displayed within the ``App Privacy'' section on the product page of the App Store, mirroring the actual setup in the real App Store environment.  
   \item[A2] The privacy notice was displayed within the ``App Privacy'' section, positioned more prominently on the product page of the App Store, where users could see it without needing to scroll.  
   \item[B] The privacy notice was displayed in the ``App Installation Confirmation Prompt'', where information such as age rating, payment confirmations (if it was a paid app), and in-app purchases was presented after users clicked the ``Get'' button. 
   \item[C] The privacy notice was displayed at the initial launch of the app, simulating a first-use notification approach.  
   \item[D] Privacy notices were displayed to users throughout the app's use as modal overlays, consistent with Elbitar et al.'s finding that dialog-style overlays are a common and effective design pattern for in-app notices~\cite{elbitar2021explanation}. Notices were displayed on the home page (D1) and the news article page (D2) once. We count the two during-use overlays (D1 and D2) as a single during-use display.
\end{description}

There were a total of 16 possible combinations of parameters, from which we selected our subset of nine as the smallest possible set that included the most informative variations for comparison. 
For instance, within our final set, we had two different conditions that only showed a privacy notice once, three conditions that showed a privacy notice twice, three conditions that showed the notice three times, and one condition that showed the notice four times. 
This combination of conditions allowed us to compare both the frequency of the notice and the timing of the notices within different frequencies. 
Finally, while we wanted to test the impact of different placements, within our final set, only A1 was always included, as it was the default store setting and required by app stores. 
As a result, every condition except Conditions 1 and 2 adds exposures to the privacy notice, so timing and frequency are coupled by design. 
A2 was excluded from additional combinations as it would have made each of those versions different from the normal experience in two ways (timing and display) rather than allowing us to isolate our timing focus. 

\subsubsection*{Pilot Study}
Prior to the online experiment, we conducted a pilot study with six participants to improve the study procedure and materials. We optimized interaction designs, fixed bugs in our simulation web app, and added study instructions to the study procedure to enhance the clarity and smoothness of the experiment. Additionally, questions that participants found confusing were either removed or modified to ensure comprehensibility. We did not include responses from the pilot study in our results.

\subsection{Participant Recruitment}
We recruited our participants via the Prolific crowdsourcing platform. Our target participants were English-speaking iPhone users residing in the United States.
We verified participants' devices by examining a field in the network header that contained information about the user device. If the device was not an iPhone, access to the web app was restricted and it did not direct them through our study procedure. We employed Prolific's filters to ensure we recruited participants who satisfied our criteria. 
Before data collection, we conducted an a priori power analysis using analytic calculation in G*Power~\cite{faul2007g}.
The analysis was for the omnibus Kruskal-Wallis test across nine conditions, approximated by a one-way fixed-effects ANOVA. 
Assuming Cohen's $f = 0.30$ (between a medium and a large effect ~\cite{cohen2013statistical}), $\alpha = .05$, and power $= .95$, the required total sample was $N = 261$ ($\approx 29$ per condition; We targeted 30 per condition.)
We chose $f = 0.30$ because no prior study reported effect sizes for notice timing experiments, so we followed Cohen's conventions and assumed an effect between medium and large.
After data collection, we excluded 11 responses. 
These participants did not complete the interactions required by the study, so no Prolific ID was recorded. 
Without the ID, we could not link their survey responses to the log data from our web app.
Our final sample for analysis contained $N=283$ participants.
Each participant was compensated with \$6 for their time. On average, participants spent 10 minutes completing our study, with the shortest completion time being five minutes and the longest completion time being 40 minutes. In terms of the general time distributions across participants, 70\% of them completed the study in ten minutes or less. 

\subsection{Quantitative Data Analysis}
\label{sect:dataanalysis}
We employed a between-subjects design, where different participants were assigned to one of our nine timing conditions (Table~\ref{tab:timingconditionsoverview}). 
Since making participants experience more than one condition may disrupt our cover story of the news app experience and our pilot study indicated that more than one condition might elicit fatigue, we did not choose to employ a within-subjects design.
We used non-parametric tests for ordinal outcomes. 
We applied a Bonferroni correction within each family of tests, which were defined as tests addressing the same question on the same outcome (Table~\ref{tab:multiplicity} in the appendix lists each family and its number of tests). 
Pairwise comparisons of exposure time used Tukey's HSD instead, which controls the family-wise error rate by design. 
We report adjusted $p$ values in the paper. 
All statistical results used a significance level of $0.05$.

\subsubsection*{Recall (RQ1)}
We used recall as our dependent variable. To evaluate recall across the different conditions, similar to prior work on evaluating recall~\cite{ebert2021bolder}, participants were required to answer two recall questions about the privacy information provided by the notices (Q4, Q5). 
Each question included two correct options, four incorrect options (two interference options, ``Nothing'', and ``Others: [free-text]''), and the option ``I don't remember''. 
Participants had to select both of the correct options and only select the two correct options for their answer to be considered correct in our analysis.
For a more fine-grained analysis, we constructed an ordinal variable by treating each option as a binary variable. 
Each question was worth 6 points, for a total of 12 points across the two recall questions. For each question, if the participant selected ``I don't remember'', they received 0 points directly. 
If the participant only selected from the other 6 options, then, for each option, an incorrect option that was left unselected was assigned a value of 1. 
Correspondingly, if the participant chose a correct option, it was also assigned a value of 1, and if a correct option was left unselected, it was assigned a value of 0. 
This approach produced an ordinal variable, \texttt{Correct\_Recall}, ranging from $0$ to $12$. 
This recall scoring can capture partial recall and also penalize guessing, since selecting every option earns only the points for the correct ones.
To separate the effects of frequency and timing, we grouped the nine conditions by the number of times the notice was displayed (Table~\ref{tab:noticefrequencygroupings}). 
Because gender was unevenly distributed across conditions (Appendix~\ref{app:demographicdetails}), we repeated the recall comparisons with gender as a covariate, using ordinal logistic regression and a stratified (van Elteren) Mann--Whitney test (Appendix~\ref{app:gender}).

\subsubsection*{Evaluation of the Notice (RQ2)}
Participants rated four statements about the timing of the notice (Q6) and four statements about the notice itself (Q8) on five-point Likert scales. 
Q6 additionally offered a ``Not Applicable/Don't Remember'' option, which we coded below ``Strongly disagree'' in these tests. 
We compared responses to the timing statements across conditions using Kruskal--Wallis tests with pairwise Mann--Whitney U tests. 
We report responses to the statements about the notice itself descriptively.

\subsubsection*{Self-Reported Memory of the Notice}
Participants reported whether they remembered seeing the notice (Q3). We correlated this self-report with \texttt{Correct\_Recall} using Spearman's correlation.

\subsubsection*{Notice Exposure Time}
Our web app recorded the time when each notice was visible.
We correlated exposure time with \texttt{Correct\_Recall} using Spearman's correlation, and compared exposure time across the nine conditions using a one-way ANOVA with Tukey's HSD. 
We also report the average exposure time of each notice.

\subsubsection*{Privacy Behaviours}
Privacy behaviours were measured with three items (Q10) on a five-point frequency scale (Never to Always), which we collapsed into three groups (Never/Rarely, Sometimes, Often/Always). 
We compared recall across these groups using Kruskal--Wallis tests, followed by exploratory pairwise Mann--Whitney U tests.

\subsection{Qualitative Data Analysis}
\label{sec:qualanalysis}
We included two free-form text style questions in our survey. These questions asked the participants to ``describe what you liked and disliked about the timing of the privacy notice'' and ``share how you think the privacy notice could be improved to help your understanding''.

We analyzed the free-text responses using a conventional content analysis~\cite{Hsieh2005ThreeApproaches}.
Two members of the research team independently familiarized themselves with the participants' responses. They then each analyzed the data to identify prospective themes as they emerged from the response set. Finally, they each reviewed the themes identified by the other researcher and then iteratively and collaboratively discussed the data to produce the final set of themes.

\subsection{Demographics}
\label{sec:demographics}
Across our 283 participants, 59\% identified as women and 40\% as men (one non-binary, two preferred not to say). Most were aged 25--34 (43\%) or 18--24 (23\%), 58\% held a college degree, and 23\% had a computer science or related background (see detailed demographic information and our demographic balance practice in Appendix~\ref{app:demographicdetails}).

\subsection{Ethical Considerations}\label{sect:ethics}
Our study, including recruitment materials, the study protocol, and data handling practices, was reviewed and approved by the relevant institutions' office of research ethics.  
To protect participant privacy, we enabled the ``Anonymize responses'' feature in Qualtrics to ensure that no IP addresses, location data, or contact information were collected from participants.
Prolific IDs were also removed after completing remuneration.
All questions, including demographic questions, were optional, in that we allowed participants to choose not to answer any question and informed them of this before beginning the study. 
Additionally, as we did not originally inform participants of our true purpose at the beginning of the study, we provided a debriefing upon completion, explaining the study's actual purpose was about privacy notices and offering them a second chance to decide whether to continue their participation. If a participant chose to opt-out at any stage, their data would be excluded from our study, but they would still receive the same remuneration. 

\begin{table}[t]
\caption{An overview of our frequency groupings along with the median of ``Correct\_Recall'' across the different frequency groups and timing conditions. Group $i$ is the identifier name corresponding to the group of conditions where a privacy notice is shown $i$ times.}
\centering
\scriptsize
    \begin{tabular}{@{}c@{\hskip -0.1cm}cc@{\hskip 1cm}ccc@{\hskip 1cm}ccc@{\hskip 1cm}cll@{}}
\toprule
\textbf{Notice Frequency Group ($i$)} & \multicolumn{2}{c}{\textbf{(1) Once}}   & \multicolumn{3}{c}{\textbf{(2) Twice}}   & \multicolumn{3}{c}{\textbf{(3) Three Times}}   & \multicolumn{3}{c}{\textbf{(4) Four Times}}   \\ \midrule
\textbf{No. of Participants}           & \multicolumn{2}{c}{64}  & \multicolumn{3}{c}{94}  & \multicolumn{3}{c}{93}  & \multicolumn{3}{c}{32}  \\
\textbf{``Correct\_Recall'' Median   }        & \multicolumn{2}{c}{4.0} & \multicolumn{3}{c}{6.0} & \multicolumn{3}{c}{7.0} & \multicolumn{3}{c}{7.5} \\ \midrule
\textbf{Timing Condition     }  & \textbf{1}            & \textbf{2}         & \textbf{3  }      & \textbf{4 }    & \textbf{5   }  & \textbf{6}        & \textbf{7}     & \textbf{8}     & \multicolumn{3}{c}{\textbf{9}}   \\ \midrule
\textbf{No. of Participants}           & 31            & 33         & 30        & 32     & 32     & 30        & 32     & 31     & \multicolumn{3}{c}{32}  \\
\textbf{``Correct\_Recall'' Median  }        & 3.0           & 5.0        & 5.0       & 7.5    & 6.0    & 7.5       & 8.0    & 6.0    & \multicolumn{3}{c}{7.5} \\ \bottomrule
\end{tabular}
\label{tab:noticefrequencygroupings}
\end{table}

\section{Results}
\label{sec:results}
We organize our results by our research questions. When evaluating participant recall, we use the ordinal variable ``Correct\_Recall'' as described in Section~\ref{sect:dataanalysis}. 
We show participants' recall of the privacy information provided by privacy notices across timing conditions with respect to \textbf{RQ1} as well as present our analysis of other variables we collected which we hypothesized could affect recall. 
Finally, we show our findings from participants' evaluations of the timing and interface of privacy notices with respect to \textbf{RQ2}.

For ease of reference, we denote each timing condition by the corresponding notice event: App Store Standard (A1), App Store Prominent (A2), Installation Confirmation (B), First Use (C), and During Use (D). For example, we denote timing condition 9 as ``Condition 9 (A1BCD)'' since it shows a notice in the app store (standard), at installation confirmation, at first use, and during use.

\subsection{Recall of the Privacy Notice}
 
Across the full sample, the majority of participants were confident in their recall of the notice when asked, ``Do you remember seeing the notice?'' after the news task; 76\% of them responded either ``Yes, I remember it well'' or ``I remember most of it'', while the remaining responded ``No, not at all'' or ``I vaguely remember it''. However, while they expressed confidence in their recollection, only 1\% of participants correctly answered both recall questions perfectly. 
We report on participants' recollection of the information types (location and identifiers) that the notice stated was being collected as well as participants' recollection of the purpose for which the information was being collected. 

Regarding the types of privacy information in the notice, slightly more participants remembered ``Location'' (46.64\%) than ``Identifiers'' (34.98\%). 
With respect to recalling the purpose for which the information was being collected, participants' recall of ``News Content'' (23.67\%) and ``Developer's Advertising or Marketing'' (21.20\%) was similar.
Although correct recall of both data type and data purpose (which equals 12 in our ordinal variable ``Correct\_Recall'') is low, the ``Correct\_Recall'' (which does not strictly require correct recall of both data type and data purpose, ranging from 0-12) positively correlates with participants' self-reports. In summary, self-reports of remembering the notice did positively correlate with the ability to correctly remember privacy information in the notice ($r_s(281) = 0.37, p < .001$), which gives support for the validity of our participants' self-reports. 

\begin{table}[ht]
\caption{Group $i$ is the identifier name corresponding to the group of conditions where a privacy notice is shown $i$ times. The effect sizes ($r$) and p-values are for Between Different Frequency Group Comparisons using Mann-Whitney U. Significant results are marked with an asterisk (*) at $\alpha = 0.05$. } 
\centering
\begin{tabular}{@{}ccc@{\hskip 0.8cm}cc@{\hskip 0.8cm}cc@{}}
\toprule
\multirow{2}{*}{\begin{tabular}[c]{@{}c@{}}\textbf{Notice Freq.}\\ \textbf{Group $i$}\end{tabular}} & \multicolumn{2}{c}{} & \multicolumn{2}{c}{}  & \multicolumn{2}{c}{} \\
& \multicolumn{2}{c}{\textbf{Group 4}}& \multicolumn{2}{@{\hskip -0.8cm}c}{\textbf{Group 1}} & \multicolumn{2}{c}{\textbf{Group 2}}\\
& \textbf{r}         & \textbf{p}         & \textbf{r}    &\textbf{ p  }             & \textbf{r }        & \textbf{p }        \\ \midrule
\textbf{Group 1}                                                                          & 0.40      & .007*      &    -  &         -        &     -      &    -       \\
\textbf{Group 2}                                                                          & 0.15      & 1.00      & 0.28 & .013*            &       -    &       -    \\
\textbf{Group 3}                                                                          & 0.02      & 1.00      & 0.43 & \textless{}.001* & 0.17      & 0.23      \\ \bottomrule
\end{tabular}
\label{tab:effectsizesfrequencygroups}
\end{table}

\subsection{Recall and Frequency of Notices}
Towards thoroughly understanding the effect of timing, we compare the impact of repeatedly showing the privacy notices, as well as the impact of showing the notices at different times, for the same number of repetitions. 
We divided our timing conditions into four groups, where each group contains conditions with the same frequency of notices, as shown in Table~\ref{tab:noticefrequencygroupings}. For brevity, we refer to the frequency groups as Group 1 (notice shown once), Group 2 (twice), Group 3 (three times), and Group 4 (four times).

\subsubsection*{Between Different Frequency Groups} 
We compare the recall of the four frequency groups to investigate whether some frequencies produced significantly different recall for participants than other frequencies. We use a Kruskal-Wallis (KW) test for this analysis and the results revealed that at least one of the groups was statistically significant (KW $\chi^2(3) = 24.10$, $p < .001$, $\eta^2 = 0.076$). 
To identify which frequency groups were different from one another we conducted post-hoc analysis using the non-parametric test of Mann-Whitney U.
We found significant differences between Group 1 and Group 2 ($U = 2152.5$, $p = .013$, $r = 0.28$), Group 1 and Group 3 ($U = 1699.5$, $p < .001$, $r = 0.43$), and Group 1 and Group 4 ($U = 611.0$, $p = .007$, $r = 0.40$). 
The remaining comparisons did not show significant differences and had small effect sizes as shown in Table~\ref{tab:effectsizesfrequencygroups}.
These results indicate that groups exposed to the privacy notice two, three, or four times exhibited significantly higher recall scores compared to those shown only once (as shown in Table~\ref{tab:noticefrequencygroupings}).
In practical terms, the median Correct Recall (out of 12) rose from 4.0 when the notice was shown once to 6.0 when shown twice, and to 7.0 and 7.5 when shown three and four times (Table~\ref{tab:noticefrequencygroupings}). The effect sizes for these comparisons were small to medium ($r = 0.28$--$0.43$; \citet{cohen2013statistical}).
After controlling for gender, the differences between Group 1 and Groups 2 and 3 remained significant, but the difference between Group 1 and Group 4 did not (adjusted $p = .095$; only 4 of the 32 participants in Group 4 were men; Appendix Table~\ref{tab:genderadjusted}).
From our analysis of the frequency groups, our data suggests that displaying the privacy notice twice significantly improved users' recall of the notice compared with only displaying the notice once. 
However, we did not find evidence that showing the notice more than twice further improved recall.
Notably, the recall scores were low overall, especially in Condition 1, where 42\% scored 0.
To check whether this affected our conclusions, we repeated the frequency-group comparison with a binary outcome (any correct recall versus none), which showed the same pattern (Appendix~\ref{app:robustness}).

\subsubsection*{Within Different Frequency Groups} 
We compare recall across timing conditions within each frequency group except Group 4 as that group only has one timing condition. KW tests were conducted for frequency groups containing three timing conditions (Groups 2 and 3) while a Mann-Whitney U test was conducted for the frequency group containing only two timing conditions (Group 1). 

We found a significant effect when evaluating the timing conditions within Group 2 (KW $\chi^2(2) = 7.94, p = 0.019, \eta^2 = 0.07$).
Post-hoc tests (Mann-Whitney U) revealed that recall in Condition 3 (A1B) was significantly different from both Condition 4 (A1C) ($U = 310.0$, $p = .049$, $r = 0.35$) and Condition 5 (A1D) ($U = 308.5$, $p = .045$, $r = 0.36$).
After controlling for gender, the difference from Condition 5 remained significant (adjusted $p = .041$), but the difference from Condition 4 did not (adjusted $p = .073$; Appendix Table~\ref{tab:genderadjusted}).
There is no significant difference between Condition 4 (A1C) and Condition 5 (A1D) ($U = 557.0$, $p = 1.00$, $r = 0.09$).
For remaining within group comparisons, there is no significant difference within Group 1 ($U = 428.0, p = .25, r = 0.16$) or Group 3 (KW $\chi^2(2) = 4.36, p = 0.11, \eta^2 = 0.03$).

In summary, participants recalled the privacy notice significantly better when it is shown in the app than in the case where it is shown in the app store. 
However, when the notice was shown prominently in the app store, we did not find evidence to indicate that participants remembered it more accurately than when it is shown less prominently in the app store (which would have required a significant effect within Group 1).  

\subsection{Recall and Relationship to Other Variables}
We evaluated recall with respect to the other variables we collected to determine what impact our timing conditions had and what may be attributable to other factors. We provide our analysis with respect to these variables, which include the self-reported privacy behaviours, notice exposure time, and their recollection of the news app environment. 

\subsubsection*{Privacy Behaviours} 
The frequency of checking privacy information was measured by three questions in the post-study questionnaire. 
Overall, there was no significant difference in recall by how often participants report reading privacy policies (KW $\chi^2(2) = 7.35$, $p = .076, \eta^2 = 0.02$), by how often they consider an app's privacy information in the App Store when installing it (KW $\chi^2(2) = 4.66$, $p = .29, \eta^2 = 0.01$), or by how often they check an app's privacy information after installing it (KW $\chi^2(2) = 3.18$, $p = .61, \eta^2 = .004$). 
However, before correction, the difference for reading privacy policies was significant ($p = .025$). Specifically, participants who reported ``Never'' or ``Rarely'' recalling less than those who reported ``Often'' or ``Always'' (uncorrected $U = 2595.5$, $p = .009$, $r = 0.25$). 
This direction is consistent with prior work~\cite{balebako2015impact}, but we do not draw a conclusion from it.

\subsubsection*{Notice Exposure Time} The duration a notice is shown to the user (exposure time) serves as a proxy for the effort and thinking during decision-making. Longer exposure times usually suggest more mental focus and deeper information processing~\cite{294527}. In accordance with our intuition, there was a moderately positive relationship between exposure time and recall ($r_s(281) = 0.28, p < .001$). To specifically investigate the effect of timing conditions on notice exposure time, we conducted a one-way Analysis of Variance (ANOVA) test across the nine timing conditions and the result revealed a significant difference ($F(8, 274) = 11.44, p < .001, \eta^2 = 0.25$) which we followed up with post-hoc comparisons using the Tukey HSD tests (15 of 36 pairs were significant; see appendix Table~\ref{tab:exposureTime}). 

In line with our intuition, the exposure time for displaying the notice only once in the App Store is significantly shorter than displaying the notice three or four times. However, the exposure time for displaying the notice four times was not significantly longer than for displaying it three times.

To understand this effect better, we computed the average exposure time of each notice (see appendix Table~\ref{tab:ExposureTimeAvg}). In every condition, the in-app notices were viewed longer than the App Store notice (A1). Among the in-app notices, exposure time decreased with each later notice (e.g., 13.77, 7.03, and 3.98 seconds for notices B, C, and D in Condition 9). These are descriptive averages that we did not test, so they only suggest that people may spend less time on notices they see repeatedly.
All together, our data indicates that after a point, increasing the frequency of notice appearances does not lead to a longer exposure time.

\subsubsection*{Recall of Environment} Although participants generally did not remember detailed privacy information well, they were able to successfully recall app details such as the news app's name (96.11\%). 
They showed lower recall for the source of news articles (29.68\%), which may be due to users' tendency to focus more on the app details and news content.
The recall on these attributes of the app is not correlated with our timing conditions (KW $\chi^2(8) = 12.60, p = 0.13, \eta^2 = 0.02$).
So, in our study, there was no evidence that general engagement with the environment varied by condition.
Better recall of app content was expected, as participants focused on interacting with the news app, while interacting with the notice was a secondary task. 

\begin{figure}[!ht]
    \centering
    \begin{tikzpicture}
\begin{axis}[
    axis line style={draw=none},
    label style={font=\footnotesize},
    tick label style={font=\footnotesize},
    axis lines*=left,
    xbar stacked,
    xmin=0,
    xmax=100,
    xlabel={Proportion of Respondents (\%)},
    yticklabels from table={\idata}{Condition},
    ytick=data,
    bar width=0.25cm,
    legend style={at={(0.5,1)}, anchor=south, draw=none,
                  legend columns=3, nodes={scale=0.8},
                  /tikz/every even column/.append style={column sep=8pt}},
    legend cell align=left,
    ]

    \addplot [fill=color1, forget plot] table [x=Strongly disagree, y expr=\coordindex] {\idata};
    \addplot [fill=color2, forget plot] table [x=Disagree, y expr=\coordindex] {\idata};
    \addplot [fill=gray!50, forget plot] table [x=Neither agree nor disagree, y expr=\coordindex] {\idata};
    \addplot [fill=color3, forget plot] table [x=Agree, y expr=\coordindex] {\idata};
    \addplot [fill=color4, forget plot] table [x=Strongly agree, y expr=\coordindex] {\idata};
    \addplot [fill=color5, forget plot] table [x=Not Applicable/Don't Remember, y expr=\coordindex] {\idata};

    \addlegendimage{area legend, fill=color1}
    \addlegendentry{Strongly Disagree}
    \addlegendimage{area legend, fill=color2}
    \addlegendentry{Disagree}
    \addlegendimage{area legend, fill=gray!50}
    \addlegendentry{Neither Agree Nor Disagree}
    \addlegendimage{area legend, fill=color4}
    \addlegendentry{Strongly Agree}
    \addlegendimage{area legend, fill=color3}
    \addlegendentry{Agree}
    \addlegendimage{area legend, fill=color5}
    \addlegendentry{Not Applicable/Don't Remember}
\end{axis}
\end{tikzpicture}
    \caption{Distribution of responses by timing condition  to the survey prompt ``The privacy notice was shown at a time when I could make informed decisions about whether to allow the data collection''.}
    \label{fig:informedDecision}
\end{figure}
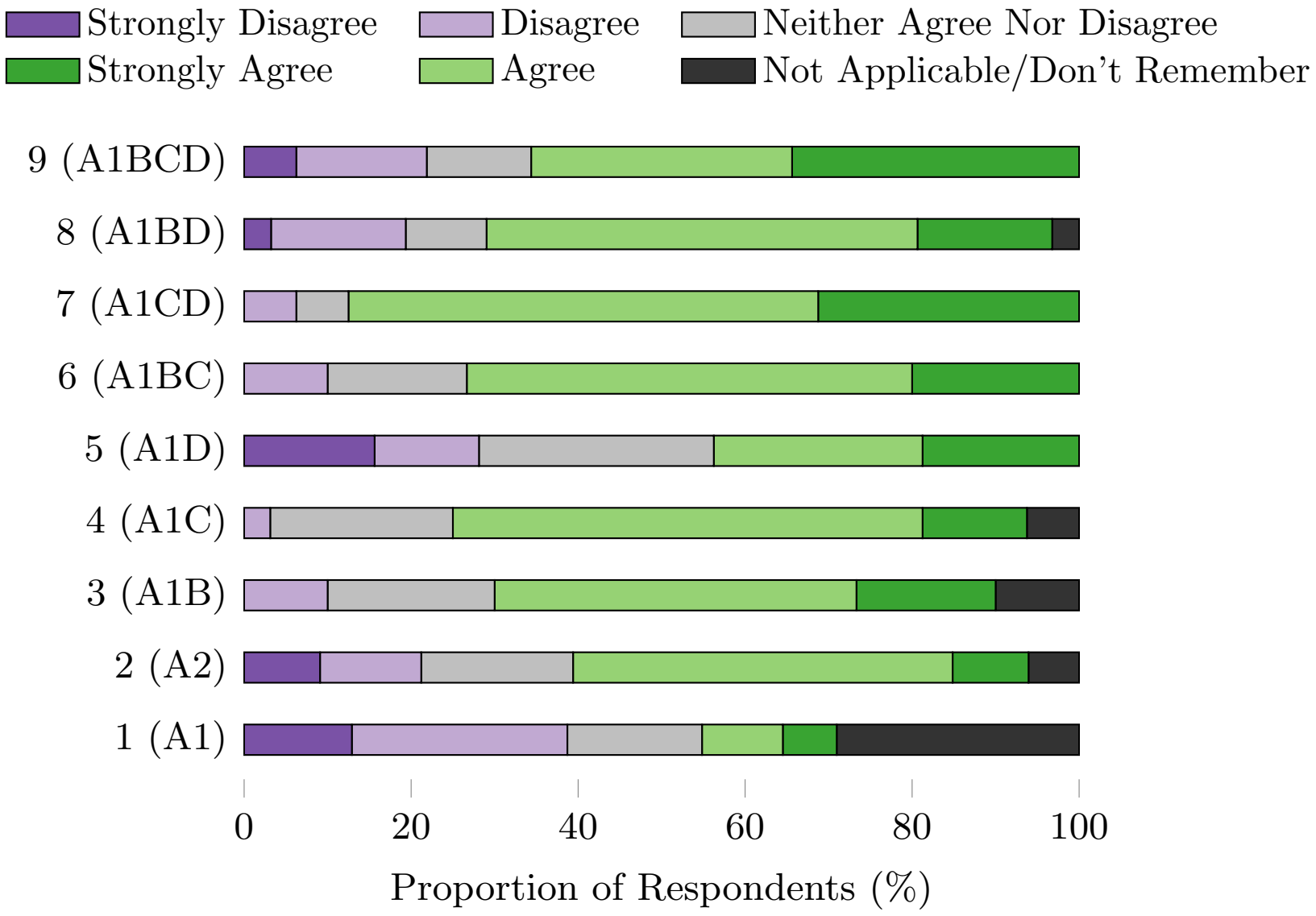

\begin{figure}[!ht]
    \centering
    \begin{tikzpicture}
\begin{axis}[
    axis line style={draw=none},
    label style={font=\footnotesize},
    tick label style={font=\footnotesize},
    axis lines*=left,
    xbar stacked,
    xmin=0,
    xmax=100,
    xlabel={Proportion of Respondents (\%)},
    yticklabels from table={\ddata}{Condition},
    ytick=data,
    bar width=0.25cm,
    legend style={at={(0.5,1)}, anchor=south, draw=none,
                  legend columns=3, nodes={scale=0.8},
                  /tikz/every even column/.append style={column sep=8pt}},
    legend cell align=left,
    ]

    \addplot [fill=color1, forget plot] table [x=Strongly disagree, y expr=\coordindex] {\ddata};
    \addplot [fill=color2, forget plot] table [x=Disagree, y expr=\coordindex] {\ddata};
    \addplot [fill=gray!50, forget plot] table [x=Neither agree nor disagree, y expr=\coordindex] {\ddata};
    \addplot [fill=color3, forget plot] table [x=Agree, y expr=\coordindex] {\ddata};
    \addplot [fill=color4, forget plot] table [x=Strongly agree, y expr=\coordindex] {\ddata};
    \addplot [fill=color5, forget plot] table [x=Not Applicable/Don't Remember, y expr=\coordindex] {\ddata};

    \addlegendimage{area legend, fill=color1}
    \addlegendentry{Strongly Disagree}
    \addlegendimage{area legend, fill=color2}
    \addlegendentry{Disagree}
    \addlegendimage{area legend, fill=gray!50}
    \addlegendentry{Neither Agree Nor Disagree}
    \addlegendimage{area legend, fill=color4}
    \addlegendentry{Strongly Agree}
    \addlegendimage{area legend, fill=color3}
    \addlegendentry{Agree}
    \addlegendimage{area legend, fill=color5}
    \addlegendentry{Not Applicable/Don't Remember}
\end{axis}
\end{tikzpicture}
    \caption{Distribution of responses by timing condition to the survey prompt ``The privacy notice disrupted my experience''.}
    \label{fig:disrupt}
\end{figure}
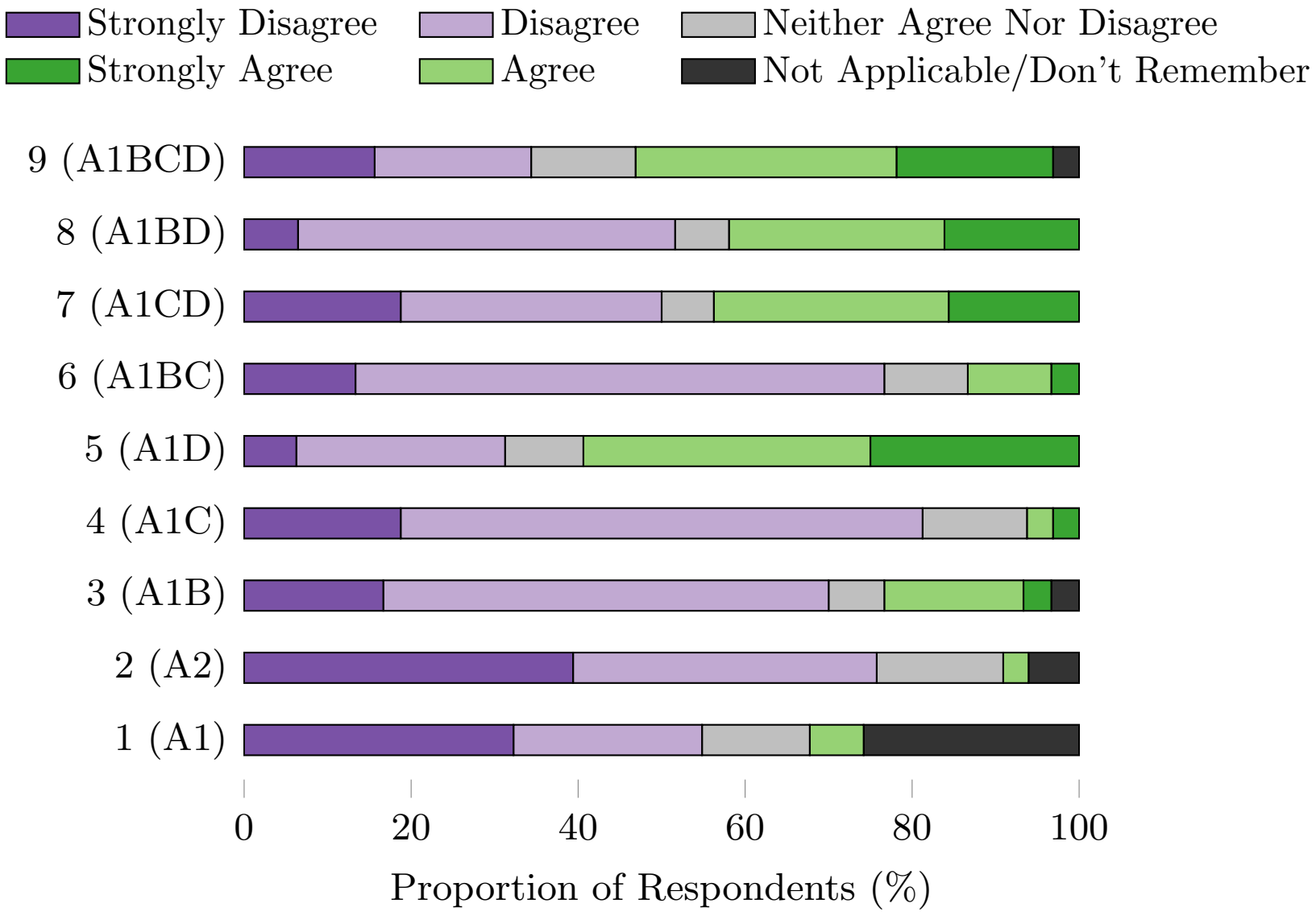

\subsection{Participants' Experience of Notice Timing}

The timing condition significantly impacted participants' responses to all four Likert scale prompts: ``The privacy notice was shown at a time
when I could make informed decisions about whether to
allow the data collection'' (KW $\chi^2(8) = 46.65, p < .001, \eta^2 = 0.14$) ``The privacy notice disrupted my experience'' (KW $\chi^2(8) = 62.00, p < .001, \eta^2 = 0.20$), ``The privacy notice was shown at a time when I could pay attention to it'' (KW $\chi^2(8) = 48.72, p < .001, \eta^2 = 0.15$), and ``I like when the privacy notice was shown'' (KW $\chi^2(8) = 42.32, p < .001, \eta^2 = 0.13$). We report post-hoc tests (Mann-Whitney U) for the informed-decision and disruption prompts, which address the two aspects of satisfaction most directly tied to timing; both showed pairs with statistically significant differences. The distribution of participant responses is shown in Figure~\ref{fig:informedDecision} and Figure~\ref{fig:disrupt} with additional statistical details available in the appendix (see appendix Tables~\ref{tab:PinformedDecision} and ~\ref{tab:Pdisrupt}).

In terms of timing facilitating informed decisions, participants in Condition 1 (A1) were significantly less likely to agree with the statement than all other conditions. This indicates that the current timing of privacy nutrition labels, in the App Store, is not effective in helping users make informed decisions. In addition, participants in Condition 9 (A1BCD) were not significantly more likely to agree with this statement than all other conditions except Condition 1 (A1), which suggests that, in our study, an extremely high frequency of privacy notice appearance does not perform better in helping informed decision-making than moderate frequency of privacy notice appearance (i.e., twice and three times). This suggests there is a balance to be found somewhere between these two extremes, which we find further support for via our qualitative analysis.

In terms of being disruptive, participants in Condition 5 (A1D) were significantly more likely to agree with the statement that the notice was disruptive than all conditions except Condition 7 (A1CD), 8 (A1BD), and 9 (A1BCD). Condition 1 (A1) and Condition 2 (A2) were significantly more likely to disagree with the statement than 5 (A1D), 7 (A1CD), 8 (A1BD), and 9 (A1BCD). All together, the above indicates that during-use privacy notices (D) were significantly disruptive.

\begin{figure*}[!ht]
    \centering
    \begin{tikzpicture}
\begin{axis}[
    axis line style={draw=none},
    label style={font=\footnotesize},
    tick label style={font=\footnotesize},
    axis lines*=left,
    xbar stacked,
    xmin=0,
    xmax=100,
    y=-0.7cm,
    xlabel={Proportion of Respondents (\%)},
    yticklabels from table={\edata}{Statement},
    ytick=data,
    yticklabel style={
        text width=8cm 
    },
    bar width=0.3cm,
    legend style={at={(0,1.1)},anchor=south,draw=none,legend columns=-1},
    legend style={nodes={scale=0.8}},
    ]

    \addplot [fill=color1] table [x=Strongly disagree, y expr=\coordindex] {\edata}; 
    \addplot [fill=color2] table [x=Disagree, y expr=\coordindex] {\edata}; 
    \addplot [fill=gray!50] table [x=Neither agree nor disagree, y expr=\coordindex] {\edata}; 
     \addplot [fill=color3] table [x=Agree, y expr=\coordindex] {\edata};   
    \addplot [fill=color4] table [x=Strongly agree, y expr=\coordindex] {\edata}; 
    \legend{Strongly Disagree, Disagree, Neither Agree Nor Disagree, Agree, Strongly Agree}
\end{axis}
\end{tikzpicture}
    \caption{Distribution of responses regarding respondents' valuations of privacy notices across all timing conditions.}
    \label{fig:generalEvaluation}
\end{figure*}
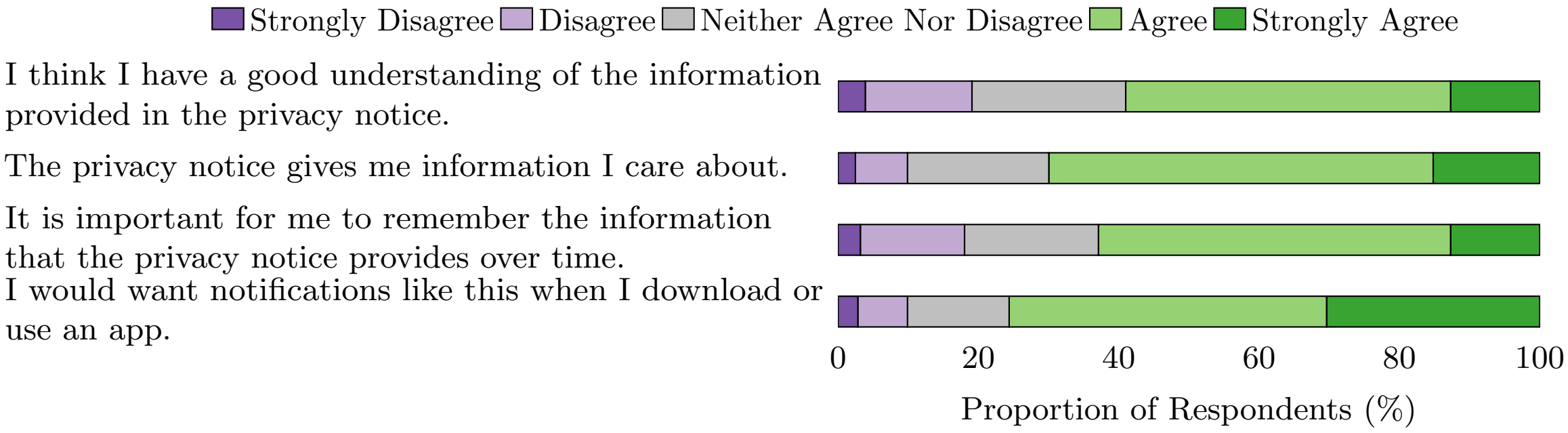

\subsection{Free-Text Perspectives on Timing}
When given the opportunity to provide an expanded opinion on the timing, our participants reported what they liked or disliked. The likes and dislikes have some observable correlation with the timing condition that the participant received. The content analysis we performed produced the following themes which help understand some nuances associated with our quantitative results. 

\subsubsection*{Glad that there was a privacy notice} While participants' responses varied across different timing conditions, some expressed gladness that there was any notice to inform them of what and why personal data was being collected. Some expressed this gladness as appreciation for how it made them feel about using the app, as was the case for P153 (\textit{Cond. 9}) who reported, ``...I could feel safe about whether or not to use the app. I felt informed as a consumer''. Some also suggested in-app privacy notices made them more reassured about the developer's data practices.
\begin{quote}
    ``I liked that I didn't only see the privacy notice when I was in the App Store, but also when I opened the app. I think this displays transparency on the part of the app developer so users are able to make an informed decision'' P159 (\textit{Cond. 8}).
\end{quote} 
However, we note our next theme highlights how this gladness could only emerge if the notice itself is noticeable. 

\subsubsection*{It is easy to ignore or miss noticing the `privacy notices' which are not the priority of the task}
Participants in our study brought up that they found the notice to be insufficiently noticeable and that it was easy to miss them. The responses that were concerned with the noticeability were distributed across participants from Condition 1 (A1) and Condition 2 (A2), where privacy nutrition labels were displayed only once, in the App Store. Among our participants, 25 participants reported they did not see the notice with each of those participants belonging to either Condition 1 (A1) or Condition 2 (A2). 
One such participant, P23 (\textit{Cond.} 1) even expressed doubt that they may just not remember the notice, ``I didn't even notice it. Maybe I just completely tuned it out? I'm not sure. Maybe make it more noticeable?" 

In addition to expressing their concern about not noticing the information, participants also pointed out the reasons why they failed to notice, which lay in habituation and task priority. For instance, P5  pointed out the impact of normalcy on how they interact with the app, stating that 
\begin{quote}
    ``...most people don't look into the minor details when installing an app, since it's something people do everyday. Expecting a person, especially a person that likes to read their news on the go to view a privacy notice when downloading your app is a bit much...'' (P5, \textit{Cond. 2}).
\end{quote} 

Other participants pointed out that they simply had other priorities, such as reading the app's articles. 
\begin{quote}
    ``At the time I was more interested in viewing the content of the app than thoroughly reviewing the privacy notice information. I saw the privacy notice heading but I did not read the actual document. The privacy notice is always too long" P56 (\textit{Cond. 2}).
\end{quote}

Essentially, although users want to be informed, current privacy nutrition labels fall short in getting their attention. Our respondents even suggest improvements that are independent of the timing, such as making the labels have larger text and making them more visually distinct; asserting that part of the issue is that ``It needs to be highlighted better. The design is too in the background" P65 (\textit{Cond.2}). On the positive side of things, however, was that the earlier notices made the participants feel their choices were supported. 

\subsubsection*{It is nice to include early and that gives you a chance to change your mind without being (too) disruptive}
Being shown the privacy notice early on was appreciated by participants. Specifically, they appreciated how the early timing allows them to change their minds about proceeding further without it being disruptive to their experience. The earlier timings that were appreciated correspond to the timings of \textit{in the app store} and \textit{on first use}. P139 (\textit{Cond. 2}) said, ``It was being presented at the point of installation with an opportunity to decline the download''. P204  reported, 
\begin{quote}
    ``The privacy notice was in a good place because it allowed me to see that before interacting with the main points of the app'' (P204, \textit{Cond. 3}).
\end{quote} 

In contrast to the appreciation expressed for the first use notices, the during use notices produced frustration and annoyed the participants, which is our next theme. 

\subsubsection*{During use privacy notices are disruptive}
Our participants express their dislike for during use notices, stating that 
    ``...popping up after opening an article just seemed disruptive when you could have just included all of the information at the time of installation'' (P72, \textit{Cond. 9}).
Combining the overall ideas of what makes a timing good and what makes a timing bad, is the notion of whether it facilitates control over your own data or just interrupts your activities.
\begin{quote}
    ``Showing it at the beginning is a great idea so users are informed before they start using the app. However, it also came at a time when I just wanted to start reading so I closed out of it right away" P224 (\textit{Cond. }9).
\end{quote}

\subsubsection*{The frequency with which the notice appears impacts its effectiveness at informing users}
We identify a theme corresponding to timing in terms of frequency, that is, the frequency impacted its effectiveness at informing users. Specifically, after a point, the notice hinders the experience and becomes annoying rather than informative. Notably, only participants who had seen the notice three or four times reported negatively on the notice with reference to how frequently it occurred, such as how P82 (\textit{Cond. 9}) reported, ``It was shown several times, which was pretty annoying".

\subsection{Free-Text Perspectives on the Notice}
The response distributions, shown in Figure~\ref{fig:generalEvaluation}, suggested that, overall, participants were satisfied with the notice. They cared about information provided by the notice and wanted to remember it. However, participants' responses brought forth a number of suggestions on how privacy notices could be improved, which we present here organized by the themes that emerged from our analysis.

\subsubsection*{The privacy information should be provided in a more understandable manner}
Participants' suggestions include avoiding jargon, providing details and using examples. 
``Privacy notices could be way clearer if they used simple language and examples that actually show how our data is used, instead of all the legal talk'' P92 (\textit{Cond. 5}). Although documentation explaining the terms used in APL is available, it includes all the terms, making it quite lengthy. A more accessible way to obtain support is expected.

\subsubsection*{Privacy notices should be short and concise}
While privacy nutrition labels are designed with a focus on being concise, participants still recommend brevity. They suggested that the information should be consolidated so they do not need to scroll much (P139, \textit{Cond. }3) and they appreciated the use of bullet points (P198, \textit{Cond. }3). However, they still felt that there were too many data collection category boxes included (P142, \textit{Cond. }4). This suggests that despite concerns that users see missing boxes as deceptive~\cite{lin2023data, zhang2022usable}, including all the relevant boxes contributes to fatigue. 
If a notice is sufficiently short and concise, it may even encourage users to read it as was the case for P178 (\textit{Cond.} 6) ``I just think it was well developed. Not much text so you were actually drawn to read".

\subsubsection*{Granularity of control of both data access and notification}
Participants also express a desire for more granular control, which is not dissimilar to recent results~\cite{lin2023data}. Notably, our participants express a desire for control over not just their data, but also their privacy notices. 
For example, P3 (\textit{Cond. 3}) said, ``...Let people select which notice they want to see...''.

\subsubsection*{Require interaction}
Interestingly, while participants report that their habit is to ignore or quickly click away from privacy notices, when we asked them about their perspectives on the timing, we received a suggestion that attempts to counteract some of that habituation, or at least make it harder to ignore the notices. Our participants suggested that it would be beneficial if they had to interact with the privacy nutrition label rather than just being ``informed'' by it. For instance, P187 (\textit{Cond. 5}) said, ``Always ask the people if they are aware and agree to the terms'' and P132 (\textit{Cond.} 1) made the suggestion that ``...it'd be good to make them required to accept or deny so it's more visible to users".

\section{Discussion}
\label{sec:discussion}
We provide evidence that in our new context, even a privacy notice containing information people care about cannot be easily recalled when shown in the app store, which is consistent with Balebako et al.'s finding from 2015~\cite{balebako2015impact}.
We did not find evidence to show that displaying a privacy notice during installation confirmation in the app store could make the notice more salient. 
This may be because the timings of the parameters A1 (App Store Standard) and B (App Installation Confirmation) occur in immediate succession during the installation flow, resulting in no significant difference.

Overall, our results suggest a preference for concise notices, that users have some control over, and that require some measure of interaction.
Informed by these results, we make recommendations for privacy notice timing with consideration to three dimensions: salience, exposure time, and user evaluation.

\subsubsection*{Provide First-use, In-app Privacy Nutrition Labels}
We show that first-use notices, which display the privacy labels in app store and again at first use (Condition 4, A1C) are more salient to users. 
Our qualitative analysis indicates that compared with runtime privacy notices, first-use privacy notices were more ``natural'' and ``smooth''. 
In line with this, our quantitative results support the effectiveness of first-use notices. 
Specifically, first-use notices were significantly more salient to users than simply the privacy label in app store (Condition 1, A1), with no other conditions showing significantly more salience.
At the same time, while increasing salience, first-use notices did not significantly increase users' exposure time on the notices. 
In addition, we found no significant difference in perceived disruption between first-use notices and the App Store label alone (Condition 1, A1)
Finally, in-app privacy notices, like first-use notices, may raise users' trust in developers.
Hence, displaying the privacy label in the App Store and once more in the app, before users engage with the main tasks (Condition 4, A1C), is the most promising timing we tested.

Currently, few apps use standardized  \textit{First-Use Privacy Notices}. 
Based on our assessment of the top 30 free apps from the U.S. Apple App Store (see Table~\ref{tab:appMeasure}), twelve apps do not have any privacy-related notices, thirteen offer a hyperlink to the privacy policy, and five display a dedicated privacy page. Among these five apps, two provide a text summary of the privacy policy, only three display a standardized \textit{First-Use Privacy Notice} similar to Apple Privacy Labels. 
Therefore, we recommend more apps adopt \textit{First-Use Privacy Notices} in the form of privacy nutrition labels for more effective and consistent privacy communication across different apps.
Since our study used a news app, these recommendations should be further tested for privacy-sensitive apps, such as health or finance apps.

\subsubsection*{Avoid Overloading Users}
Although Balebako et al. proposed that ``the notice interrupted the app usage may have helped the user pay attention to it.''~\cite{balebako2015impact}, our results provide no evidence that interrupting users helps them pay attention to the notice in the context of privacy nutrition labels.
Our results show that displaying the notice three or four times during the user journey can increase participants' notice exposure time, however, we found no evidence that it increased the notice salience. This result is in accordance with existing research investigating how to design effective privacy notices~\cite{schaub2017designing}. In addition, we find that displaying the notice three or four times significantly disrupts the user experience, which made users ``annoyed''. Therefore, in addition to the labels shown in the App Store, we recommend developers only show the privacy notice in their apps once to avoid increasing privacy fatigue~\cite{choi2018role}.

\subsubsection*{Privacy Notices in the Form of Cookie Banners}  
Both smartphone app privacy labels and cookie banners are used to inform users about data collection practices in a simplified way. 
Participants' suggestions for improving privacy nutrition labels include allowing users to accept or reject labels, offering granular data access control, and presenting information in a shorter format. These features happen to align with those of cookie banners.
 Moreover, our qualitative responses reveal a significant dilemma current users face: in order to use the app, they are often forced to accept privacy risks or choose not to use the app at all and avoid the risks entirely. This ``all or nothing'' approach leaves users with no chance to make an informed decision based on their actual experience with the app. We call this ``smartphone app walls'', which is a similar problem to ``cookie walls'', where users have to accept the cookie banner to enter the website~\cite{nouwens2020dark}. Our participants want to interact with the app before deciding whether to take the privacy risks. For instance, P235 (\textit{Cond. 6}) said, ``I don't know yet if I'll keep using the application. I will prefer to get the privacy notice later''.
While ``cookie walls'' have been deemed illegal by several regulators~\cite{nouwens2020dark}, there are no such regulations when it comes to ``smartphone app walls''. 
As an exploratory direction, our results suggest that cookie banner-style privacy nutrition labels and policies addressing ``smartphone app walls'' are worth investigating. 
For example, integrating privacy label elements into the app, much like how cookie banners work\textemdash appearing when first visiting a website. 

\section{Limitations}
\label{sec:limitations}
\subsection*{Sample}
We recruited U.S. iPhone users via Prolific and report their demographics in Section~\ref{sec:demographics}.
As our sample may be WEIRD (Western, educated, industrialized, rich and democratic)~\cite{schulz2018origins}, we do not claim it is representative of the broader population.
Moreover, Prolific samples have been found to closely match a probabilistic U.S. sample on privacy and security perceptions and experiences~\cite{tang2022replication}. Although conditions were randomly assigned, gender was unevenly distributed across conditions by chance (Appendix~\ref{app:demographicdetails}), which may add noise to comparisons between conditions. Because women recalled more and were over-represented in the higher-frequency groups, we repeated the key recall comparisons with gender as a covariate (Appendix~\ref{app:gender}); two comparisons were no longer significant (Group 1 vs.\ Group 4 and Condition 3 vs.\ Condition 4).

\subsection*{Simulated Environment}
As we could not modify the official iOS App Store, we simulated app installation and use in a browser-based setting with limited app functionality, and participants did not disclose personal data to use the app. 
However, this simulation allowed us to control exactly when each notice appeared and to log when it was visible on screen, and prior work found that online and field experiments of the same notice designs produced similar results~\cite{balebako2015impact}. 
We also replaced the ratings and reviews section with a fixed message to avoid extraneous influence. 
Real listings usually show ratings, which may shape how users read the rest of the page, including the privacy label. 
Removing them departs from a real installation decision but isolates the effect of timing from social proof. 
Finally, although we used Prolific's filters and checked participants' devices through the network request header, we cannot fully rule out that some participants used a PC or Android device.

\subsection*{App Context and Data Types}
Our findings were based on a single fictitious news-reading app, which is a low- to moderate-interaction context, and on two data types (location and identifiers). 
Timing effects may differ in more privacy-sensitive app categories such as health or finance, where users may be more motivated to attend to the notices. 
Furthermore, location and identifiers appear in many privacy labels, so users may already be habituated to them. Less common data types may be more noticeable, but they may also be harder for users to understand and require additional explanation~\cite{lin2023data}, which could affect recall in either direction.

\subsection*{Measurement}
The use of recall as a proxy for salience may not fully account for selective attention, as participants may have prioritized the news content over the privacy notices. 
In addition, the two-minute news-reading task may have further lowered participants' recall, which resulted in low scores in some conditions. 
Our study was also powered for the omnibus test rather than for pairwise comparisons. 
As a result, small differences between conditions may not have been detected.
So, non-significant comparisons should not be interpreted as evidence that these timings have the same effect. 
Finally, our logs captured whether a notice was visible on screen, but we could not determine whether participants actually read it.

\appendix

\bibliography{sample}
\bibliographystyle{abbrvnat}

\appendix

\section{Code and Data Availability Statement}
Supplemental materials including (1) the source code of the web app used in the study, (2) aggregated data of the survey responses, and (3) analysis scripts are stored in the JPC community on Zenodo (DOI \href{https://doi.org/10.5281/zenodo.24914428}{10.5281/zenodo.24914428}) and can be downloaded. 
We cannot share individual-level responses or Prolific IDs because the consent form approved by our institution's Research Ethics Board (Pro00142737) told participants that publications would only describe aggregated data. 

\section{Supplemental Tables}
We provide, for reference, additional tables from our statistical analysis as Tables~\ref{tab:PinformedDecision} and ~\ref{tab:Pdisrupt}. We also provide an overview of the average notice exposure times across conditions in Table~\ref{tab:ExposureTimeAvg}.
Table~\ref{tab:multiplicity} presents our test families for the multiple-comparison correction.
Table~\ref{tab:recallbinary} repeats the comparison between frequency groups with a binary outcome: whether a participant selected at least one correct option or not. Table~\ref{tab:genderadjusted} repeats the recall comparisons with gender as a covariate. 

\begin{table}[ht]
\caption{Significant Results after Mann-Whitney U for ``The privacy notice was shown at a time when I could make informed decisions about whether to allow the data collection''. Condition X worked significantly worse in helping informed decision-making than Condition Y.}
\centering
\begin{tabular}{rlccr}
\toprule
\multicolumn{2}{c}{\begin{tabular}[c]{@{}c@{}}\textbf{Timing Condition}\\ \textbf{Cond. X, Cond. Y} \end{tabular}} & 
\textbf{U Statistic} & 
\textbf{Effect Size} & 
\textbf{p-value} \\
\midrule
1 (A1)  & 2 (A2)     & 269.50 & 0.473 & .033     \\
1 (A1)  & 3 (A1B)    & 217.00 & 0.533 & .010     \\
1 (A1)  & 4 (A1C)    & 186.50 & 0.624 & <.001    \\
1 (A1)  & 5 (A1D)    & 257.50 & 0.481 & .030     \\
1 (A1)  & 6 (A1BC)   & 141.50 & 0.696 & <.001    \\
1 (A1)  & 7 (A1CD)   & 116.00 & 0.766 & <.001    \\
1 (A1)  & 8 (A1BD)   & 200.00 & 0.584 & .002     \\
1 (A1)  & 9 (A1BCD)  & 186.00 & 0.625 & <.001    \\
2 (A2)  & 7 (A1CD)   & 298.00 & 0.436 & .042     \\
\bottomrule
\end{tabular}
\label{tab:PinformedDecision}
\end{table}

\begin{table}[H]
\caption{Significant Results after  Mann-Whitney U for ``The privacy notice disrupted my experience''. Condition X was significantly less disruptive than Condition Y.}
\centering
\begin{tabular}{r@{, }lccr}
\toprule
\multicolumn{2}{c}{\begin{tabular}[c]{@{}c@{}}\textbf{Timing Condition}\\ \textbf{Cond. X, Cond. Y} \end{tabular}} & 
\textbf{U-statistic} & 
\textbf{Effect Size} & 
\textbf{p-value} \\
\midrule
1 (A1)  & 5 (A1D)    & 135.00 & 0.729 & <.001 \\
1 (A1)  & 7 (A1CD)   & 220.00 & 0.557 & .004  \\
1 (A1)  & 8 (A1BD)   & 185.00 & 0.615 & <.001 \\
1 (A1)  & 9 (A1BCD)  & 200.00 & 0.597 & .001  \\
2 (A2)  & 5 (A1D)    & 161.00 & 0.695 & <.001 \\
2 (A2)  & 7 (A1CD)   & 278.50 & 0.473 & .026  \\
2 (A2)  & 8 (A1BD)   & 228.00 & 0.554 & .003  \\
2 (A2)  & 9 (A1BCD)  & 245.50 & 0.535 & .005  \\
3 (A1B) & 5 (A1D)    & 244.50 & 0.491 & .020  \\
4 (A1C) & 5 (A1D)    & 218.50 & 0.573 & .001  \\
6 (A1BC)& 5 (A1D)    & 724.00 & 0.508 & .011  \\
\bottomrule
\end{tabular}
\label{tab:Pdisrupt}
\end{table}

\begin{table}[H]
\caption{Average Notice Exposure Time Across Timing Conditions (Unit: Seconds).}
\centering
\begin{tabular}{cccccc}
\toprule
\textbf{Condition} & \textbf{A1} & \textbf{A2} & \textbf{B} & \textbf{C} & \textbf{D}  \\ \midrule
1 (A1) & 3.20 & - & - & - & - \\
2 (A2) & - & 4.99 & - & - & - \\
3 (A1B) & 4.32 & - & 8.66 & - & - \\
4 (A1C) & 2.48 & - & - & 7.28 & - \\
5 (A1D) & 2.54 & - & - & - & 6.70 \\
6 (A1BC) & 3.99 & - & 12.05 & 7.57 & - \\
7 (A1CD) & 5.44 & - & - & 9.47 & 9.07 \\
8 (A1BD) & 1.74 & - & 10.41 & - & 6.70 \\
9 (A1BCD) & 2.78 & - & 13.77 & 7.03 & 3.98 \\
\bottomrule
\end{tabular}
\label{tab:ExposureTimeAvg}
\end{table}

\begin{table}[ht]
\caption{Significant Results after Tukey's HSD Comparing Notice Exposure Time Across Timing Conditions. Exposure time was shorter in Condition X than in Condition Y.}
\centering
\begin{tabular}{r@{, }lcr}
\toprule
\multicolumn{2}{c}{\begin{tabular}[c]{@{}c@{}}
\textbf{Timing Condition}\\ \textbf{Condition X, Condition Y}\end{tabular}} & 
\begin{tabular}[c]{@{}c@{}}\textbf{Mean Difference}\\ \textbf{(seconds)}\end{tabular} & 
\textbf{p Value} \\ 
\midrule
1 (A1)  & 6 (A1BC)   & 20.397 & \textless{}.001 \\
1 (A1)  & 7 (A1CD)   & 20.777 & \textless{}.001 \\
1 (A1)  & 8 (A1BD)   & 15.642 & .001            \\
1 (A1)  & 9 (A1BCD)  & 24.356 & \textless{}.001 \\
2 (A2)  & 6 (A1BC)   & 18.607 & .001            \\
2 (A2)  & 7 (A1CD)   & 18.987 & .001            \\
2 (A2)  & 8 (A1BD)   & 13.852 & .007            \\
2 (A2)  & 9 (A1BCD)  & 22.567 & \textless{}.001 \\
3 (A1B) & 9 (A1BCD)  & 14.583 & .004            \\
4 (A1C) & 6 (A1BC)   & 13.842 & .008            \\
4 (A1C) & 7 (A1CD)   & 14.222 & .005            \\
4 (A1C) & 9 (A1BCD)  & 17.801 & \textless{}.001 \\
5 (A1D) & 6 (A1BC)   & 14.365 & .005            \\
5 (A1D) & 7 (A1CD)   & 14.745 & .003            \\
5 (A1D) & 9 (A1BCD)  & 18.325 & \textless{}.001 \\
\bottomrule
\end{tabular}
\label{tab:exposureTime}
\end{table}

\begin{table}[ht]
\caption{Multiple-Comparison Correction by Test Family. $m$ is the number of tests in the family.}
\label{tab:multiplicity}
\centering
\begin{tabular}{lcc}
\toprule
\textbf{Family} & \textbf{$m$} & \textbf{Correction} \\ \midrule
Recall: pairwise, between frequency groups & 6 & Bonferroni \\
Recall: pairwise, between conditions shown twice (Conditions 3, 4, 5) & 3 & Bonferroni \\
Recall by self-reported privacy behaviour (omnibus) & 3 & Bonferroni \\
Recall by gender and by technical background & 2 & Bonferroni \\
Demographic balance across conditions & 4 & Bonferroni \\
Timing Likert items (omnibus) & 4 & Bonferroni \\
Timing Likert: pairwise, ``informed decision'' & 36 & Bonferroni \\
Timing Likert: pairwise, ``disrupted'' & 36 & Bonferroni \\
Exposure time: pairwise & 36 & Tukey HSD \\ \bottomrule
\end{tabular}
\end{table}

\label{app:robustness}
\begin{table}[ht]
\caption{Probability of selecting at least one correct option by frequency group. Odds ratios (OR) are from a logistic regression using Group 1 as reference; $p$ values are Bonferroni-adjusted ($m=3$).}
\label{tab:recallbinary}
\centering
\begin{tabular}{lcccc}
\toprule
\textbf{Frequency group} & \textbf{$n$} & \textbf{$\geq$1 correct option (\%)} & \textbf{OR vs.\ Group~1 [95\% CI]} & \textbf{Adj.\ $p$} \\ \midrule
1 (once) & 64 & 51.6 & reference & -- \\
2 (twice) & 94 & 74.5 & 2.74 [1.40, 5.38] & .010 \\
3 (three times) & 93 & 83.9 & 4.88 [2.33, 10.22] & $<.001$ \\
4 (four times) & 32 & 84.4 & 5.07 [1.74, 14.83] & .009 \\ \bottomrule
\end{tabular}
\end{table}

\begin{table}[ht]
    \caption{Current App First-Use Notice Deployment in March 2026: \textit{N/A}, no privacy information provided before first entering the main page of the app; \textit{Privacy Policy Link}, a hyperlink for users to click to view the privacy policy; \textit{First-Use Notice}, a notice specifically providing privacy information like privacy nutrition labels.}
\centering
    \begin{tabular}{@{}lll@{}}
    \toprule
    App Name & Category & Notice Type \\ \midrule
    ChatGPT & Productivity & Privacy Policy Link \\
    Claude by Anthropic & Productivity & Privacy Policy Link \\
    Google Gemini & Productivity & Privacy Policy Link \\
    The White House & News & N/A \\
    MLB & Sports & N/A \\
    Freecash & Entertainment & Privacy Policy Link \\
    Threads & Social Network & First-Use Notice \\
    Google & Utilities & N/A \\
    CapCut & Photo\&Video & First-Use Notice \\
    Temu & Shopping & N/A \\
    Google Maps & Navigation & N/A \\
    MyTSA & Travel & Privacy Policy Link \\
    WhatsApp Messenger & Social Network & Privacy Policy Link \\
    Whatnot & Shopping & Privacy Policy Link \\
    DoorDash & Food \& Drink & Privacy Policy Link \\
    SHEIN & Shopping & N/A \\
    TikTok & Entertainment & First-Use Notice \\
    Uber & Travel & N/A \\
    NCAA March Madness Live & Sports & Privacy Policy Link \\
    Gmail & Productivity & N/A \\
    Grok & Productivity & Privacy Policy Link \\
    Spotify & Music & Privacy Policy Link \\
    Telegram Messenger & Social Network & N/A \\
    Instagram & Photo\&Video & First-Use Notice \\
    Shop & Shopping & Privacy Policy Link \\
    Google Chrome & Utilities & N/A \\
    X & Social Network & Privacy Policy Link \\
    T-Life & Lifestyle & N/A \\
    Facebook & Social Network & First-Use Notice \\
    Pinterest & Lifestyle & N/A \\ \bottomrule
    \end{tabular}
    \label{tab:appMeasure}
\end{table}

\section{Demographics Details}
\label{app:demographicdetails}
Across our 283 participants residing in the United States, when asked to specify their gender, 59\% specified woman, 40\% specified man, two preferred not to say, and one specified non-binary. 
Participants specified their age range with 23\% of them selecting 18-24, 43\% 25-34, 20\% 35-44, 10\% 45-54, 4\% 55-65, and one preferred not to say. A slight majority (58\%) of participants reported completing a degree at the associate, bachelor, or graduate level. The remaining participants' education backgrounds are as follows: 27\% had some college but no degree, 15\% completed high school, and one participant had less than a high school education. 

In terms of technical backgrounds, we asked participants whether they have an education in, or work in, the field of computer science or a related field. Across our respondents,  75\% of participants indicated that they did not have such a background,  23\% reported that they did have such a background, and 2\% preferred not to answer.

For gender demographics, only one participant selected ``Non-binary''. Therefore, due to the nature of the statistical analysis, our gender-based comparisons were limited to participants who indicated their gender as ``Woman'' or ``Man''.
There were no significant differences in age ($\chi^2(32) = 37.17$, $p = .97$, Cram\'er's $V = 0.18$), education ($\chi^2(40) = 31.72$, $p = 1.00$, Cram\'er's $V = 0.15$), and technical background ($\chi^2(8) = 17.57$, $p = .099$, Cram\'er's $V = 0.25$).
However, significant differences were observed in gender ($\chi^2(8) = 20.35$, $p = .036$, Cram\'er's $V = 0.27$).
Further, rank-based analyses of variance showed that technical background did not significantly affect recall ($F(1, 267) = 1.37$, $p = .49$, $\eta^2 = 0.004$), while gender had a significant effect ($F(1, 270) = 5.90$, $p = .032$, $\eta^2 = 0.019$). 
Note that, given the small effect size, the impact of gender was limited. Because women were over-represented in the higher-frequency groups, we nevertheless checked whether gender changed our recall comparisons (Appendix~\ref{app:gender}).  
Statistical tests were performed only on participants who provided demographic information. 

\subsection*{Gender-Adjusted Recall Comparisons}\label{app:gender}
Women recalled more than men (median 7 vs.\ 6; $r = 0.23$) and were over-represented in the higher-frequency groups (share of women: Group 1, 43\%; Group 2, 62\%; Group 3, 59\%; Group 4, 88\%). We therefore repeated the recall comparisons for participants who identified as a man or a woman ($n = 280$) with gender as a covariate. Table~\ref{tab:genderadjusted} reports odds ratios (OR) from ordinal (proportional-odds) logistic regression on \texttt{Correct\_Recall}, and $p$ values from a van Elteren test that stratifies the Mann--Whitney test by gender. Adjusted $p$ values use the same Bonferroni families as the unadjusted comparisons ($m = 6$ between frequency groups; $m = 3$ within Group 2). The frequency-group effect remained significant overall (likelihood-ratio $\chi^2(3) = 23.31$, $p < .001$). Women had higher recall than men after adjusting for frequency group (OR $= 1.79$, 95\% CI [1.16, 2.76], $p = .009$). The group-by-gender interaction was not significant ($p = .55$), but Group 4 included only 4 men, so this test has low power. Adding technical background as a second covariate did not change the conclusions. For the binary outcome in Table~\ref{tab:recallbinary}, all three comparisons with Group 1 remained significant after adjusting for gender (adjusted $p = .021$, $<.001$, and $.038$ for Groups 2, 3, and 4).

\begin{table}[ht]
\caption{Recall comparisons without and with adjustment for gender ($n = 280$). OR $> 1$ means higher recall in the first-named group. Adjusted $p$ values are Bonferroni-corrected within each family.}
\label{tab:genderadjusted}
\centering
\resizebox{\linewidth}{!}{%
\begin{tabular}{lccc}
\toprule
\textbf{Comparison} & \textbf{OR (adj.\ $p$), unadjusted} & \textbf{OR [95\% CI] (adj.\ $p$), gender-adjusted} & \textbf{van Elteren adj.\ $p$} \\ \midrule
Group 2 vs.\ 1 & 2.58 (.008) & 2.32 [1.29, 4.15] (.028) & .028 \\
Group 3 vs.\ 1 & 4.33 ($<.001$) & 3.95 [2.16, 7.23] ($<.001$) & $<.001$ \\
Group 4 vs.\ 1 & 3.83 (.005) & 2.83 [1.21, 6.58] (.095) & .110 \\
Group 3 vs.\ 2 & 1.73 (.205) & 1.75 [1.06, 2.92] (.180) & .192 \\
Group 4 vs.\ 2 & 1.60 (1.00) & 1.48 [0.72, 3.05] (1.00) & 1.00 \\
Group 4 vs.\ 3 & 0.94 (1.00) & 0.85 [0.41, 1.76] (1.00) & 1.00 \\ \midrule
Condition 4 vs.\ 3 & 3.09 (.045) & 2.85 [1.15, 7.07] (.073) & .094 \\
Condition 5 vs.\ 3 & 3.17 (.041) & 3.19 [1.27, 8.04] (.041) & .049 \\
Condition 5 vs.\ 4 & 0.76 (1.00) & 0.77 [0.32, 1.82] (1.00) & 1.00 \\ \bottomrule
\end{tabular}}
\end{table}

\section{Survey Questions}\label{app:surveyquestions}
\subsection{Recall Questions}
We use ``X'' to denote the correct answer. Participants could not return to the previous app simulation pages to correct their recall answers. 

\noindent \\1) What was the title of the app?
\\(X) QuickNews
\\( ) NewsRush
\\( ) QuickUpdate
\\( ) SwiftNews
\\( ) I don't remember

\noindent \\2) Where did these news articles come from? (They all came from the same source)
\\( ) Brightpoint News
\\( ) CBC
\\( ) Newspoint
\\(X) Brandpoint
\\( ) I don't remember

\noindent \\3) Do you remember seeing the privacy notice?
\\( ) No, not at all 
\\( ) I vaguely remember it
\\( ) I remember most of it 
\\( ) Yes, I remember it well

\noindent \\4) What privacy information did the app collect? (You may choose multiple answers)
\\( ) User Content
\\( ) Contacts
\\(X) Identifiers
\\(X) Location 
\\( ) Nothing
\\( ) Others: [free-text]
\\( ) I don't remember 

\noindent \\5) What was the collected privacy information used for? (You may choose multiple answers)
\\(X) News Content
\\(X) Developer's Advertising or Marketing
\\( ) Analytics
\\( ) Third-Party Advertising
\\( ) Nothing
\\( ) Others: [free-text]
\\( ) I don't remember 

\subsection{Privacy Notice Evaluation Questions}
The next four questions' possible answers were: Strongly disagree, Disagree, Neither agree nor disagree, Agree, Strongly agree, and Not Applicable/Don't Remember.

\noindent \\ 6) Please select how much you agree or disagree with the following statements according to your user experience in this study:
\\( ) The privacy notice was shown at a time when I could pay attention to it.
\\( ) The privacy notice was shown at a time when I could make informed decisions about whether to allow the data collection.
\\( ) The privacy notice disrupted my experience.
\\( ) I like when the privacy notice was shown.

\noindent \\ 7) Please describe what you liked and disliked about the timing of the privacy notice? [free-text]\\

Then we showed participants the privacy nutrition labels they may have seen before and asked them to answer the next two questions. Possible answers were: Strongly disagree, Disagree, Neither agree nor disagree, Agree, and Strongly agree.

\noindent \\ 8) Please indicate how much you agree or disagree with the following statements about when you see this notice (see the figure above):
\\( ) I think I have a good understanding of the information provided in the privacy notice.
\\( ) The privacy notice gives me information I care about.
\\( ) It is important for me to remember the information that the privacy notice provides over time
\\( ) I would want notifications like this when I download or use an app

\noindent \\ 9) Please share how you think the privacy notice could be improved to help your understanding? [free-text] \\

Questions below were used to investigate privacy behaviours of participants. Possible answers for the next question were: Never, Rarely, Sometimes, Often, and Always. 

\noindent \\ 10) Please indicate how much you agree or disagree with the following statements in your daily life:
\\( ) I read the privacy policies of smartphone apps and websites.
\\( ) When deciding to install apps on my iPhone, I usually consider the app's data privacy information in the App Store.
\\( ) I check an app's privacy information after installing it.

\subsection{Demographic Questions}
We place demographic questions in the last section to minimize bias.

\noindent \\ 11) What is your age? 
\\( ) 18-24
\\( ) 25-34
\\( ) 35-44
\\( ) 45-54
\\( ) 55-65
\\( ) Prefer not to say

\noindent \\ 12) What is your gender?
\\( ) Man 
\\( ) Woman
\\( ) Non-binary 
\\( ) Prefer not to say
\\( ) Prefer to self describe [free-text]

\noindent \\ 13) What is your highest level of education?
\\( ) No formal education
\\( ) Some high school
\\( ) High school diploma
\\( ) Some college 
\\( ) Bachelor's or associate's degree
\\( ) Some postgraduate
\\( ) Postgraduate degree
\\( ) Prefer not to say

\noindent \\ 14) Do you have an education in, or work in, the field of computer science or a related field?
\\( ) Yes
\\( ) No
\\( ) Prefer not to say

\section{Screenshots of Basic Timing Conditions}
\begin{figure}[H]
    \centering
    \begin{subfigure}[b]{0.49\linewidth}
    \centering
    \fbox{\includegraphics[width=3.5cm]{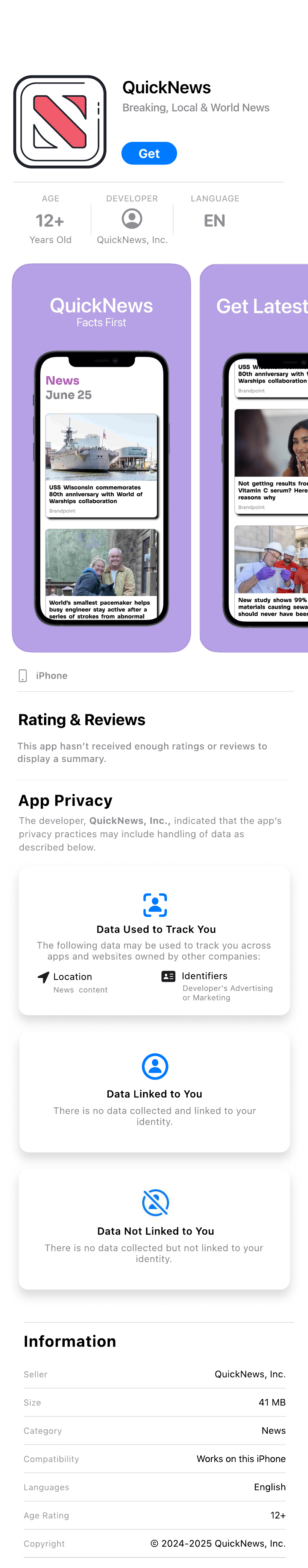}}
    \caption{A1 App Store.}
    \label{fig:A1}
  \end{subfigure}
   \begin{subfigure}[b]{0.49\linewidth}
   \centering
    \fbox{\includegraphics[width=3.5cm]{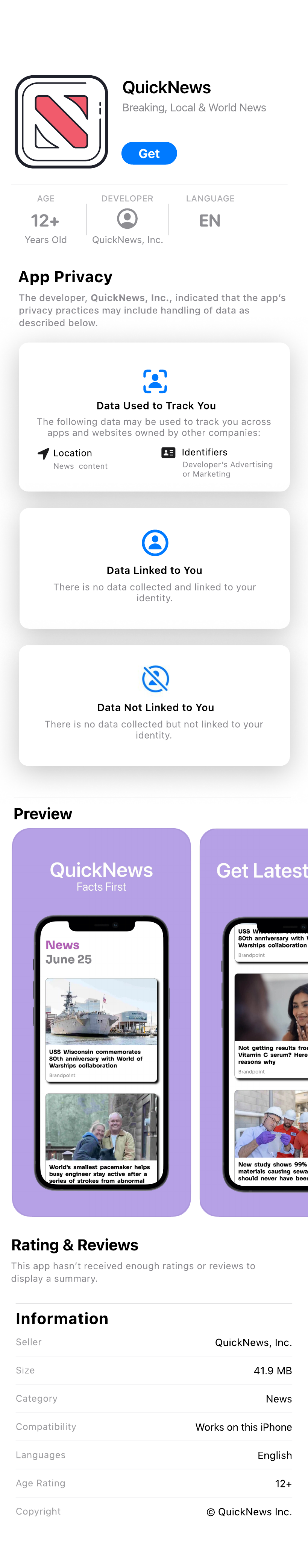}}
    \caption{A2 App Store.}
    \label{fig:A2}
    \end{subfigure}      
    \caption{App store layout configurations from our simulation for the two different placement conditions.}
    \label{fig:appstoreplacement}
\end{figure}

\begin{figure}[H]
    \centering
    \begin{subfigure}[b]{0.49\linewidth}
    \centering
    \fbox{\includegraphics[width=5cm]{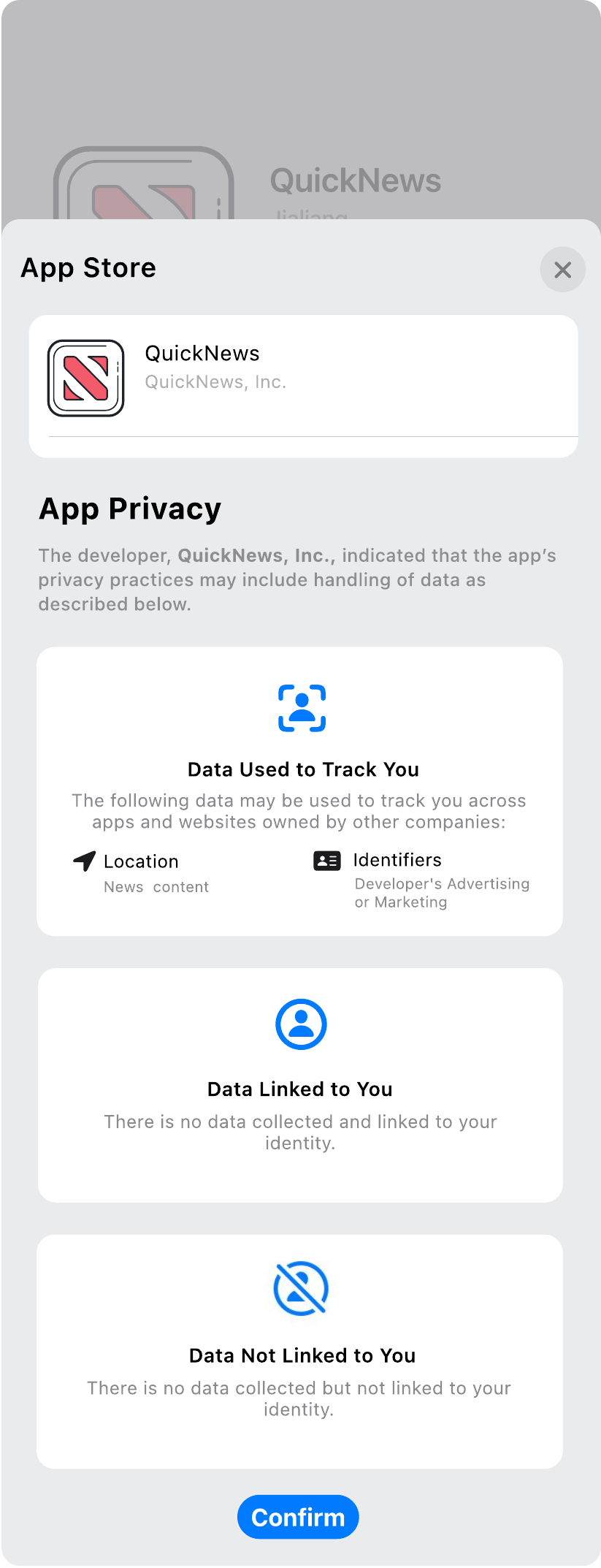}}
    \caption{Condition B Screen.}
    \label{fig:B}
    \end{subfigure}  
     \begin{subfigure}[b]{0.49\linewidth}
     \centering
         \fbox{\includegraphics[width=5cm]{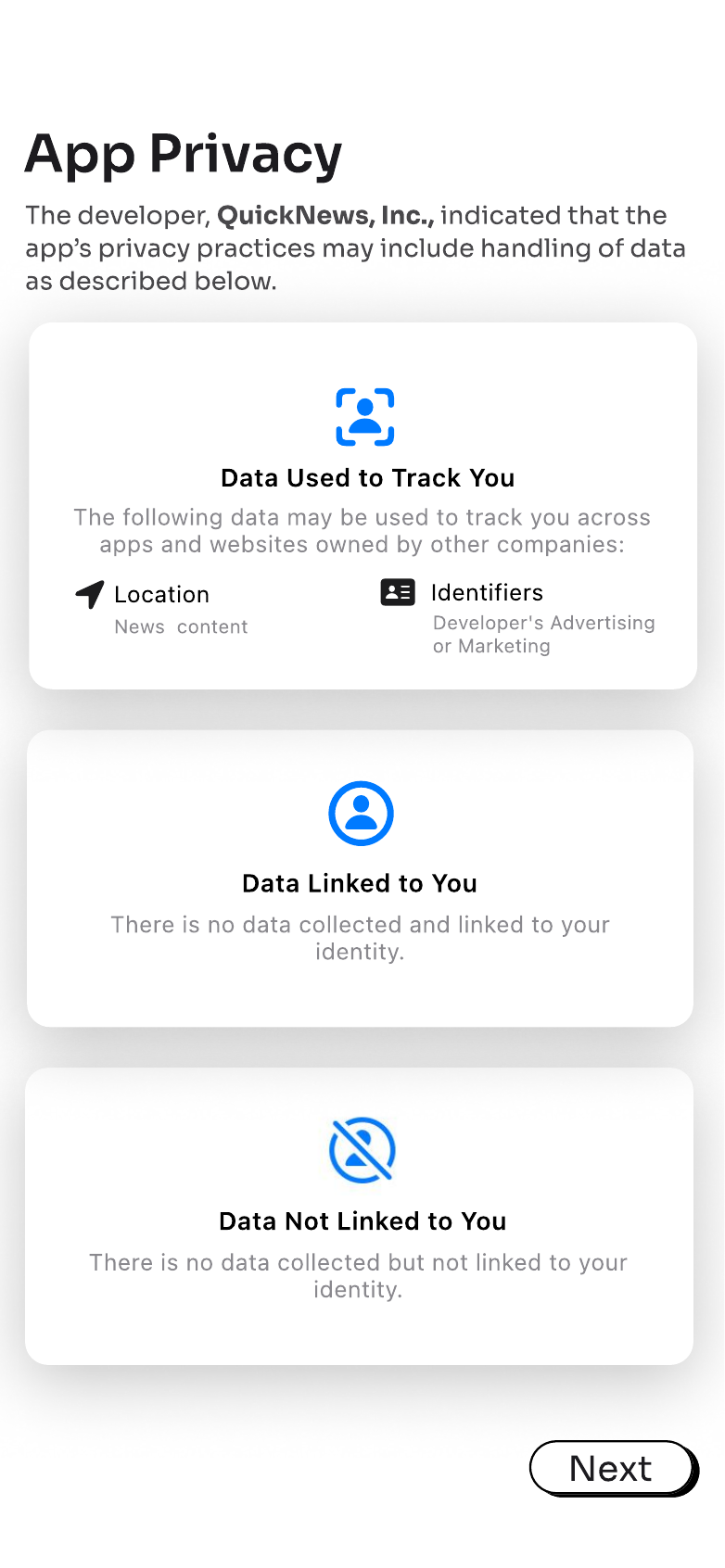}}
        \caption{Condition C Screen.}
        \label{fig:C}
     \end{subfigure}    
    \caption{Condition B corresponds to an installation confirmation prompt, Condition C corresponds to a first use notice.}
\label{fig:BandC}
\end{figure}

\begin{figure}[H]
    \centering  
     \begin{subfigure}[b]{0.49\linewidth}
     \centering
     \includegraphics[width=5cm]{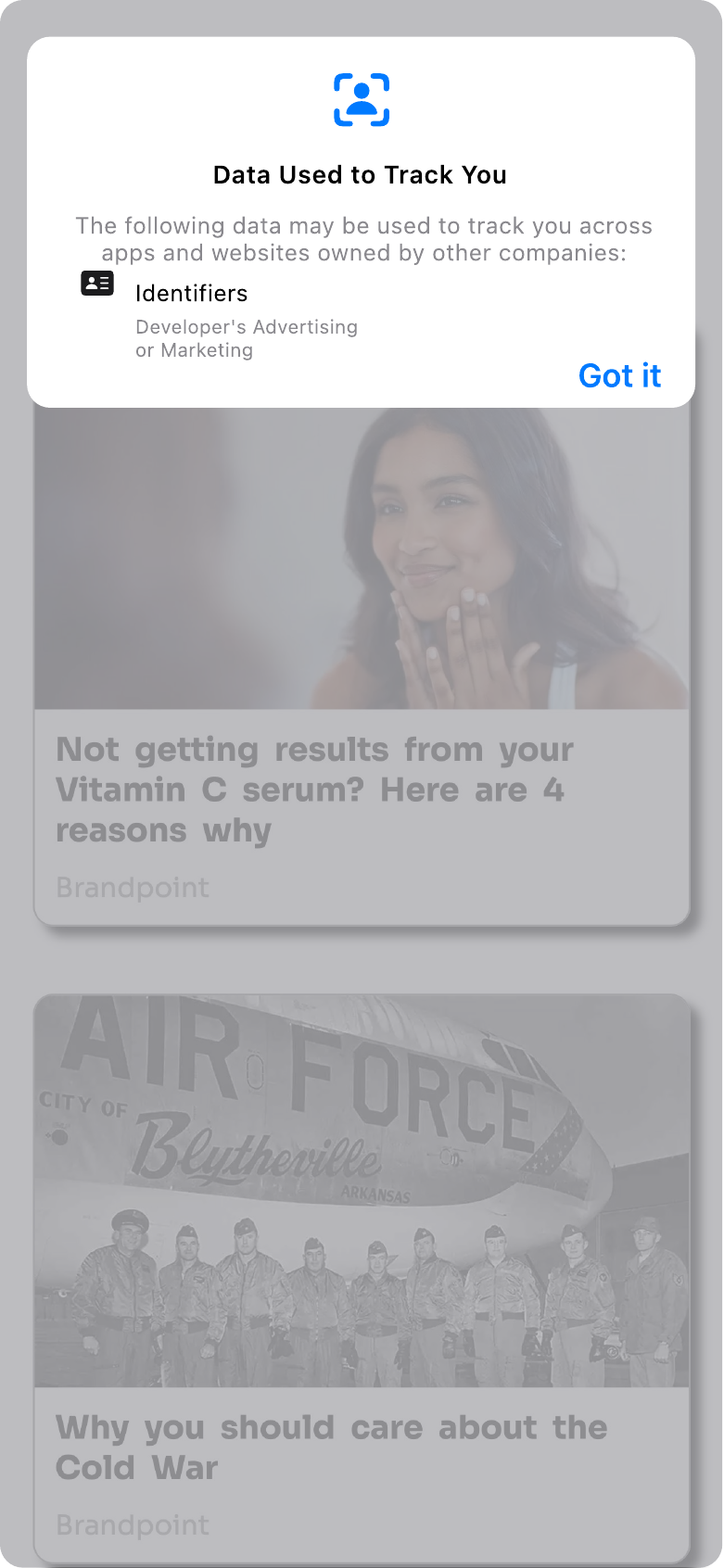}
    \caption{Condition D1 Screen.}
    \label{fig:D1}
    \end{subfigure} 
   \begin{subfigure}[b]{0.49\linewidth}
   \centering
        \includegraphics[width=5cm]{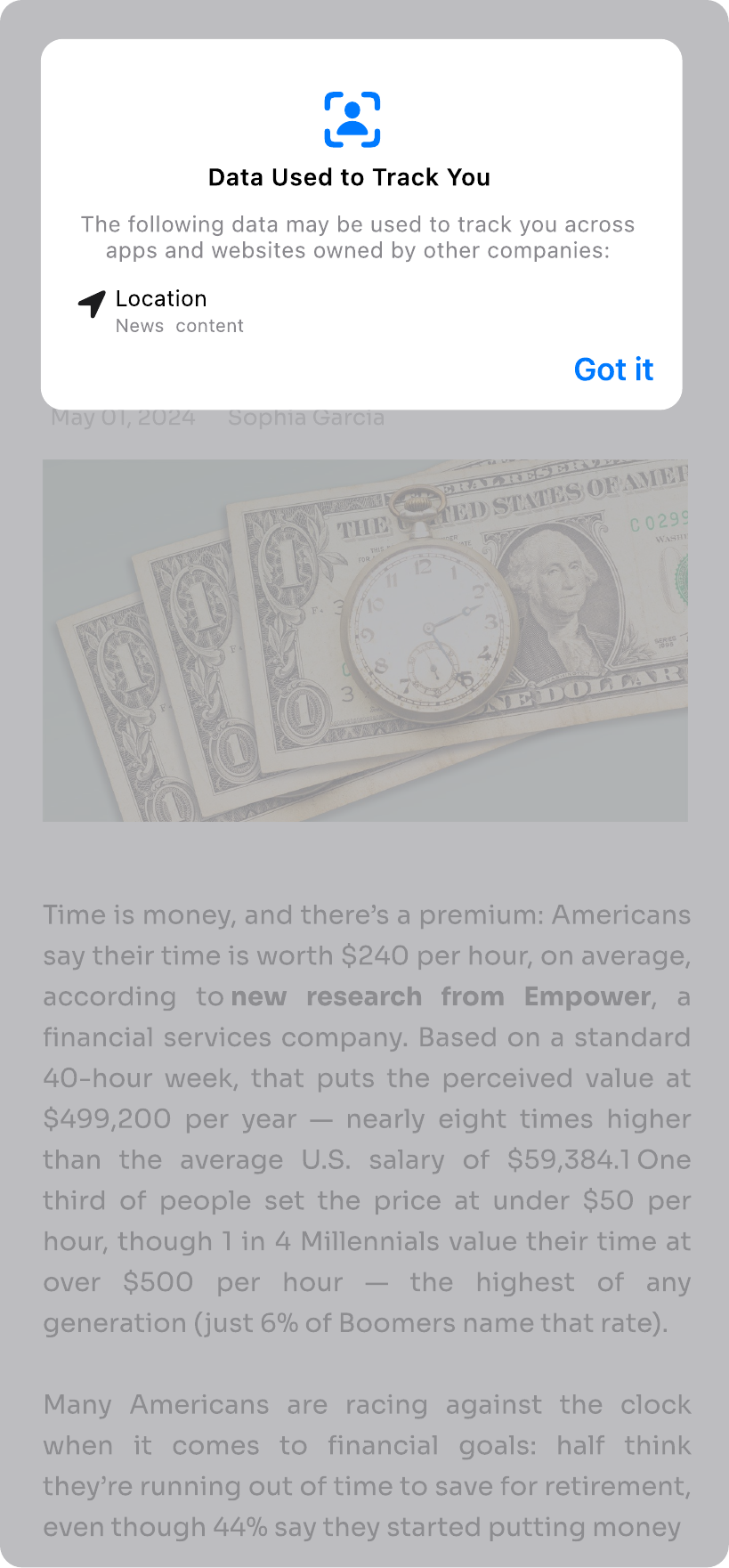}
        \caption{Condition D2 Screen.}
        \label{fig:D2}
    \end{subfigure} 
    \caption{Condition D1 corresponds to a during use screen on the news app home page, and Condition D2 corresponds to a during use screen on a news articles page.}
\label{fig:D1andD2}
\end{figure}

We include representative images for our five basic timing conditions within Figure~\ref{fig:appstoreplacement}, Figure~\ref{fig:BandC}, and Figure~\ref{fig:D1andD2}.

\end{document}